%% file: main.tex
\pdfoutput=1
\documentclass[conference]{IEEEtran}

\usepackage{cite}
\usepackage{microtype}
\usepackage{booktabs}
\usepackage{array}
\usepackage{multirow}
\usepackage{float}
\usepackage{amsmath,amssymb,amsthm}
\usepackage{algorithm}
\usepackage[noend]{algpseudocode}
\usepackage{listings}
\usepackage{xcolor}
\usepackage{tikz}
\usetikzlibrary{arrows.meta,positioning,calc,fit,backgrounds,shapes.geometric}
\usepackage[hyphens]{url}
\usepackage[scaled=0.9]{helvet}
\usepackage[hidelinks]{hyperref}
\hypersetup{pdftitle={One Intent, Many Machines: Context-Grounded, Closed-Loop LLM Orchestration of Heterogeneous Endpoint Fleets Through AI-Free Agents},pdfauthor={Daniel Kwaku Ntiamoah Addai; Samuel Teming Amoako; Kingsley Albert Egyir}}

\input{figures/styles.tex}

\newtheorem{proposition}{Proposition}

\newcommand{\sys}{\textsc{Switchboard}}
\newcommand{\figref}[1]{Fig.~\ref{#1}}
\newcommand{\tabref}[1]{Table~\ref{#1}}
\newcommand{\secref}[1]{Section~\ref{#1}}
\providecommand{\algref}{}\renewcommand{\algref}[1]{Algorithm~\ref{#1}}
\newcommand{\st}[1]{\textsf{#1}}
\newcommand{\cmd}[1]{\texttt{\small #1}}
\DeclareRobustCommand{\yes}{\tikz[baseline=-0.6ex]\fill[sbnavy] (0,0) circle (0.75mm);}
\DeclareRobustCommand{\prt}{\tikz[baseline=-0.6ex]{\draw[sbnavy,line width=0.4pt] (0,0) circle (0.75mm);\fill[sbnavy] (0,-0.75mm) arc (-90:90:0.75mm) -- cycle;}}
\DeclareRobustCommand{\no}{\tikz[baseline=-0.6ex]\draw[sbnavy,line width=0.4pt] (0,0) circle (0.75mm);}
\newcommand{\nd}{\textendash}

\lstdefinestyle{json}{basicstyle=\ttfamily\scriptsize,columns=fullflexible,
  keepspaces=true,breaklines=true,frame=single,framesep=2pt,rulecolor=\color{sbmid},
  backgroundcolor=\color{sbgray},xleftmargin=3pt,xrightmargin=3pt,aboveskip=4pt,belowskip=2pt}

\algrenewcommand\algorithmicrequire{\textbf{Input:}}
\newcommand{\IfThen}[2]{\State \algorithmicif\ #1\ \algorithmicthen\ #2}

\begin{document}

\title{One Intent, Many Machines: Context-Grounded,\\ Closed-Loop LLM Orchestration of Heterogeneous\\ Endpoint Fleets Through AI-Free Agents}

\author{\IEEEauthorblockN{Daniel Kwaku Ntiamoah Addai}
\IEEEauthorblockA{SectraTEK Lab, Prudential Associates\\
ORCID: 0009-0008-0761-081X}
\and
\IEEEauthorblockN{Samuel Teming Amoako}
\IEEEauthorblockA{SectraTEK Lab, Prudential Associates\\
ORCID: 0009-0004-2674-3467}
\and
\IEEEauthorblockN{Kingsley Albert Egyir}
\IEEEauthorblockA{SectraTEK Lab, Prudential Associates}}

\maketitle

\begin{abstract}
Operators of real fleets think in intents, such as ``which machines cannot take the monitoring-agent update, and fix the ones that can.'' Their tools think in scripts written for one operating system, one shell and one assumed state. Large language models (LLMs) can bridge this gap. But a model that writes one command for many machines fails on the machines that differ, and a model that is not told how a machine differs invents commands, flags and packages that do not exist there. We present \sys{}, a design for conversational, model-agnostic orchestration of heterogeneous endpoint fleets. A strong central LLM runs inside a tool-using harness and turns each request into a plan, a success predicate and one closed loop per endpoint. The endpoints run small agents that contain no AI: they execute shell commands and return structured results. Every dispatch carries a request identifier, and a correlation table with defined lifecycle semantics routes each response, late, duplicate and orphaned ones included, back to the record of the endpoint that produced it, while the agent executes each command at most once. Workers never share a context; cross-endpoint questions are answered by a planner that reasons over structured, schema-checked records in bounded re-plan rounds. Each loop is grounded in a three-layer context of its endpoint: a static profile, live state refreshed before the task, and the history of that endpoint's own commands and outcomes. The loop probes before it acts, verifies outcomes independently of exit codes, corrects itself from errors, and stops on explicit predicates and bounded budgets. Commands that verifiably worked become recipes, keyed by operating system, version and shell, and are reused. A synthesis step then answers the operator in the form the question asked for. We give the protocol, algorithms, a state machine, a worked example on a mixed fleet, routing and termination properties, and a pre-specified evaluation plan. \emph{This is a design paper; it reports no empirical results.}
\end{abstract}


\section{Introduction}
\label{sec:intro}

An operator responsible for a few hundred machines rarely asks a question that has one command as its answer. ``Which machines cannot install the latest monitoring-agent update, and fix the ones that can'' is one sentence; on a real fleet it is a dozen procedures. On a Windows~10 desktop with PowerShell~5.1 the answer depends on the machine policy for the installer. On a Windows Server~2022 host it depends on which package tools are present. On Ubuntu and Rocky Linux it depends on the repository, the package manager and the free space on the right file system. The intent is shared; the procedures and the states are not.

Today the operator closes this gap by hand. Configuration management encodes desired state in playbooks~\cite{ansibledocs}, and remote management consoles run approved scripts across groups of machines. Both scale with the number of machines but not with the number of \emph{intents}. Each new question needs a new script, each script assumes a platform, and each assumption that fails on some machine becomes a silent failure or a ticket. Query layers such as osquery~\cite{osquery} make a fleet readable through one language, but they answer only what their tables cover, and they do not act.

LLMs change the economics of this gap. They write shell commands from natural language~\cite{lin2018nl2bash,agarwal2021nlc2cmd,westenfelder2025llm}, use tools inside a reasoning loop~\cite{yao2023react,schick2023toolformer}, and recover from feedback~\cite{shinn2023reflexion,chen2024selfdebug}. The field has moved from single agents that operate one environment~\cite{yang2024sweagent,yang2023intercode} to multi-agent and swarm frameworks that divide work among many LLM workers~\cite{wu2024autogen,hong2024metagpt,li2023camel,openai2025agentssdk}. Vendors of endpoint platforms now ship natural-language agents for fleets~\cite{tanium2025ask,kaur2026atlasblog,connectwise2026agenticrmm,kaseya2026mcp}.

The gap is that none of these pieces, as published, makes one LLM-authored intent \emph{work on every machine}. General frameworks have no notion of an endpoint, of its identity, or of a response that arrives an hour late from a laptop that was asleep. Commercial agents act through their own sensors, catalogs or approved components. And code-generation studies show that a model writing without grounding produces plausible names that do not exist~\cite{spracklen2025package}. On a fleet such an error becomes a command that works on 80\% of the machines and fails, or does the wrong thing, on the rest.

\begin{figure*}[t]
\centering
\input{figures/fig_arch.tex}
\caption{\sys{} architecture and method. \textcircled{\scriptsize 1}~The operator states an intent in chat. \textcircled{\scriptsize 2}~The master planner resolves it into a task specification~$\tau$ and starts one isolated worker per target endpoint. \textcircled{\scriptsize 3}~Workers issue commands; each dispatch gets a request identifier (rid) and an entry in the correlation table. \textcircled{\scriptsize 4}~Per-endpoint queues and the transport deliver envelopes to agents that have no AI and run them in the named shell. \textcircled{\scriptsize 5}~Responses return keyed by (rid, eid). \textcircled{\scriptsize 6}~The table routes each response to the worker that issued it, and to that endpoint's history. \textcircled{\scriptsize 7}~Terminal records go to the synthesizer. \textcircled{\scriptsize R}~The planner sees them aggregated and may issue a follow-up task specification $\tau_{r+1}$, at most $R_{\max}$ rounds in all. \textcircled{\scriptsize 8}~The synthesizer answers in the form the operator asked for. \textcircled{\scriptsize 9}~Verified commands are admitted to the recipe library and retrieved for matching platforms. Each worker sees only its own endpoint's three context layers (bottom), which deterministic collectors on the agents keep current (dotted path). Solid arrows: commands and control; dashed: responses; dotted: telemetry.}
\label{fig:arch}
\end{figure*}
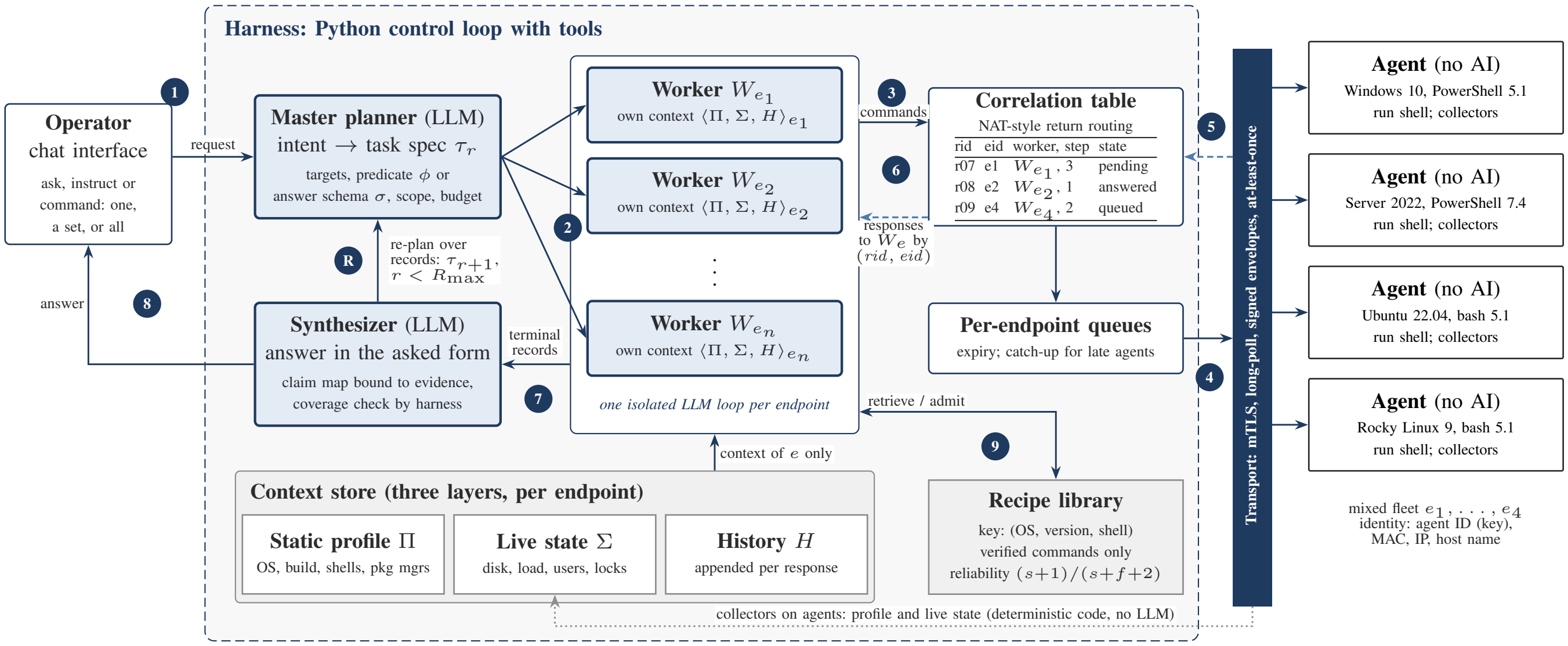

This paper proposes \sys{}, a design that closes this gap. Its thesis is that \emph{correctness per machine comes from context per machine}. A strong model writes correct commands for a machine when it is shown, accurately and freshly, what that machine is, what state it is in, and what has already worked or failed on it, and when no claim of success is believed until it has been checked on that machine. \sys{} realizes the thesis with a master planner, one isolated worker loop per endpoint, and AI-free agents on the endpoints, joined by a correlation table that routes each response back to its endpoint's record (\figref{fig:arch}). Questions about the fleet as a whole are answered above the workers, by a planner that reads structured records and may run bounded follow-up rounds. The design is open and model-agnostic. It assumes only a model that writes good scripts and reads long outputs, whether a hosted frontier model or a self-hosted one.

\textbf{Contributions.}
\begin{enumerate}
\item An architecture (\secref{sec:design}) that separates intent, planning and per-endpoint execution: a planner LLM, isolated per-endpoint worker loops and generic agents without AI, with cross-endpoint reasoning confined to the planner and synthesizer in bounded re-plan rounds over structured records.
\item Lifecycle semantics for correlation in fleet dispatch. Correlation identifiers are standard messaging practice~\cite{hohpe2003eip,jsonrpc2,oasis2012amqp}; with network address translation~\cite{rfc3022} as the intuition, we specify what they leave open: late arrivals that produce answer addenda, execution at most once through a persistent agent-side cache, offline queues with catch-up, and orphan and duplicate handling, with a routing property (\secref{sec:props}).
\item A three-layer endpoint context (static profile, live state, history) with freshness rules, which grounds version-aware command synthesis.
\item A per-endpoint closed loop with harness-evaluated success predicates and answer schemas, parser-based scope enforcement, read-only probes, verification that prefers deterministic templates and ignores exit codes, dry runs and rollback, error-driven correction and bounded budgets, with its state machine and termination bound.
\item A learned recipe library of verified commands, keyed by operating system, version and shell, and an answer-synthesis step that binds every claim to evidence.
\item A worked example on a mixed fleet (\secref{sec:walk}) and a pre-specified evaluation plan with baselines, ablations, seven hypotheses and a separate protocol stress test at scale (\secref{sec:eval}).
\end{enumerate}
We report no measurements. The agent and transport layers follow an endpoint agent architecture the first author has deployed in production. The LLM harness described here is the reference implementation, which is under construction and has not been evaluated.

\section{Background and Motivation}
\label{sec:bg}

\textbf{Heterogeneity is the rule.} A mid-size fleet mixes several operating system families, several releases of each, and several shells. The differences are not cosmetic. \cmd{Get-WmiObject} exists in Windows PowerShell~5.1 and not in PowerShell~7, which offers \cmd{Get-CimInstance}. The pipeline chain operators \cmd{\&\&} and \cmd{||} and \cmd{ForEach-Object -Parallel} exist only in PowerShell~7. Ubuntu uses \cmd{apt} and Rocky Linux uses \cmd{dnf}, and the same software can have different package names, repositories and sizes on each. State adds a second axis: a package lock held by an unattended upgrade, a pending reboot, a full \cmd{/var}, a policy that disables an updater. A command is correct only for a given combination of platform, version, shell and state.

\textbf{Why scripts and consoles do not scale to intent.} A script library grows with the product of intents, platforms and states, so it covers the common cases and leaves the rest to people. Remote execution such as PowerShell remoting~\cite{microsoft2025psremoting} or SSH runs any text on many machines but knows nothing about which text is right for each, and desired-state systems need a module for every resource on every platform~\cite{ansibledocs,burns2016borg}.

\textbf{Why a single LLM context does not either.} The obvious LLM design sends the request and a list of machines to one model and asks for a command. It fails in three ways. It writes one command, or one per operating system family, so version and state differences are lost. Facts about many machines in one long context interfere with each other, and models use information in the middle of long inputs poorly~\cite{liu2024lost}. And without per-machine facts, the model fills gaps with likely tokens: a \cmd{winget} call on a server that has no \cmd{winget}, a flag from a newer release, a package name that does not exist~\cite{spracklen2025package}. Putting retrieved facts into the prompt is the standard remedy for knowledge gaps~\cite{lewis2020rag}. \sys{} applies it per endpoint, with facts gathered by deterministic collectors rather than by the model.

\textbf{Design goals.} G1: one intent, expressed once, works on every targeted endpoint, or the answer says precisely where and why it cannot. G2: no endpoint's facts or results mix with another's. G3: success means that the goal holds on the machine, as observed, and not that a command exited with code zero. G4: offline and late endpoints are handled, not dropped. G5: the system improves with use. G6: the operator gets an answer, not a log.

\section{Related Work}
\label{sec:related}

\textbf{LLM agents and tool use.} ReAct interleaves reasoning with actions and observations~\cite{yao2023react}. Toolformer and Gorilla teach models to call tools and APIs correctly~\cite{schick2023toolformer,patil2024gorilla}. Reflexion, Self-Refine and Self-Debug use feedback, from the environment or from the model itself, to improve the next attempt~\cite{shinn2023reflexion,madaan2023selfrefine,chen2024selfdebug}. SWE-agent shows that the harness interface shapes what the model can do~\cite{yang2024sweagent}; MCP standardizes how hosts expose tools to models~\cite{anthropic2024mcp,mcp2026spec}; a survey maps the space~\cite{wang2024survey}. \sys{} uses these ideas inside each worker loop; its contribution is the multi-endpoint structure around the loop.

\textbf{Shell and command generation.} NL2Bash introduced a corpus and a parser for translating natural language to Bash~\cite{lin2018nl2bash}. The NLC2CMD competition benchmarked the task~\cite{agarwal2021nlc2cmd}, and recent work evaluates LLM translation with execution-based checks~\cite{westenfelder2025llm}. InterCode and Terminal-Bench evaluate agents that act in a terminal with execution feedback~\cite{yang2023intercode,merrill2026terminalbench}, and AgentBench includes an operating-system environment in which an agent works in a Linux shell~\cite{liu2024agentbench}. For IT automation, Pujar et al.\ generate Ansible YAML from natural language~\cite{pujar2023ansible}. All of these target one environment or one artifact at a time. \sys{} addresses the fleet case, where the environment differs per target and must be described to the model.

\textbf{Multi-agent and swarm orchestration.} AutoGen, MetaGPT and CAMEL coordinate several LLM agents through conversation, roles or standard procedures~\cite{wu2024autogen,hong2024metagpt,li2023camel}. HuggingGPT plans with one LLM and dispatches subtasks to specialized models~\cite{shen2023hugginggpt}; Swarm and the Agents SDK provide handoffs and guardrails~\cite{openai2024swarm,openai2025agentssdk}; LangGraph and Orchestral provide stateful and provider-agnostic agent frameworks~\cite{langgraph,roman2026orchestral}. A recent taxonomy of LLM-based orchestration across the IoT-edge-cloud continuum finds that none of the surveyed architectures fully combines LLM orchestration with complete feedback from the agent layer~\cite{vaccarella2026smart}. A conversational MLOps assistant routes requests to tool-specific LLM agents~\cite{fatouros2025conversational}. \sys{} differs in what its workers are. Each is bound to one physical endpoint, keeps that endpoint's identity and context, and acts through an agent that has no model. \sys{} also specifies routing, completion and verification semantics, which these frameworks leave to the application.

\textbf{Messaging and correlation.} Matching a reply to its request through an identifier is the Correlation Identifier pattern of enterprise messaging~\cite{hohpe2003eip}, and it is built into JSON-RPC's \st{id}~\cite{jsonrpc2} and AMQP's \st{correlation-id}~\cite{oasis2012amqp}. \sys{} does not claim the identifier. It specifies what fleet dispatch needs around it: one entry per (request, endpoint), late arrivals after completion, at-most-once execution across agent restarts, and offline queues with deadlines.

\textbf{Endpoint management with AI.} \tabref{tab:compare} positions approaches along the dimensions of this design space. It does not rank them: vendor internals are unknown, and a mechanism not described in public material may still exist. Tanium's Ask agent executes endpoint changes from a prompt with people in the loop~\cite{tanium2025ask}, and Atlas pauses for confirmation before state-changing actions~\cite{kaur2026atlasblog}. ConnectWise Sidekick generates scripts for technicians~\cite{connectwise2023sidekick}; ConnectWise's agentic RMM stages fixes from a vetted catalog for approval~\cite{connectwise2026agenticrmm}. Kaseya and NinjaOne expose their platforms through MCP~\cite{kaseya2026mcp,ninjaone2026katanamcp}, CrowdStrike's AgentWorks builds agents inside its platform~\cite{crowdstrike2026agentworks}, and the third-party fleet-mcp lets a model run osquery SQL through Fleet~\cite{fleetmcp}. Natural-language fleet actions therefore exist commercially. As documented, they are bound to the vendor's sensors, catalogs, components or query language, and their per-endpoint loops, correlation and verification semantics are not published. \sys{} contributes an open, model-agnostic architecture specified precisely enough to be reimplemented and evaluated.

\textbf{AIOps.} LLMs have been applied to root-cause analysis and mitigation of cloud incidents~\cite{ahmed2023recommending,chen2024rcacopilot}. AIOpsLab is a framework for evaluating agents on cloud operations~\cite{chen2025aiopslab}, and a recent survey covers the area~\cite{zhang2025aiops}. That work centers on services and telemetry; \sys{} centers on endpoints and acts through their shells. Our recipe library is related to Voyager's skill library of verified programs~\cite{wang2024voyager}, applied to a space keyed by platform rather than by game state. Our rollback follows the compensating actions of sagas~\cite{garciamolina1987sagas}. Our worker loops resemble reconciliation controllers~\cite{burns2016borg} whose actuator is a language model.

\begin{table*}[t]
\caption{Approaches positioned along the dimensions of the design space; the table positions, it does not rank. \yes{}~yes, \prt{}~partly, \no{}~no, \nd{}~not described in the cited public material, which does not mean absent: vendor internals are unknown, and commercial rows reflect only their cited announcements and documentation.}
\label{tab:compare}
\centering\footnotesize
\setlength{\tabcolsep}{3.2pt}
\renewcommand{\arraystretch}{1.12}
\begin{tabular}{@{}>{\raggedright\arraybackslash}p{3.0cm}>{\raggedright\arraybackslash}p{4.2cm}>{\raggedright\arraybackslash}p{1.9cm}cccccc@{}}
\toprule
Approach & How actions reach endpoints & Endpoint side & \begin{tabular}[c]{@{}c@{}}Intent\\input\end{tabular} & \begin{tabular}[c]{@{}c@{}}Per-endpoint\\context\end{tabular} & \begin{tabular}[c]{@{}c@{}}Loop with\\indep.\ check\end{tabular} & \begin{tabular}[c]{@{}c@{}}Async\\lifecycle\end{tabular} & \begin{tabular}[c]{@{}c@{}}Verified\\reuse\end{tabular} & \begin{tabular}[c]{@{}c@{}}Model\\choice open\end{tabular}\\
\midrule
Tanium Ask, Atlas~\cite{tanium2025ask,kaur2026atlasblog} & governed workflows across vendor solution areas; confirmation for changes & vendor agent & \yes & \prt & \nd & \nd & \nd & \no\\
ConnectWise agentic RMM~\cite{connectwise2026agenticrmm} & read-only diagnostics; fix staged from a vetted catalog, technician approves & vendor RMM agent & \yes & \prt & \nd & \nd & \nd & \no\\
NinjaOne MCP~\cite{ninjaone2026katanamcp} & platform functions through MCP under role-based permissions & vendor agent & \yes & \nd & \nd & \nd & \nd & \prt\\
Kaseya Datto RMM MCP~\cite{kaseya2026mcp} & supported automation components after approval & vendor agent & \yes & \nd & \nd & \nd & \nd & \prt\\
fleet-mcp with osquery~\cite{fleetmcp,osquery} & osquery SQL; live queries only in write mode & osquery & \yes & \prt & \no & \no & \no & \yes\\
Ansible~\cite{ansibledocs} & modules and playbooks written by people & no resident agent & \no & \prt & \prt & \no & \no & \yes\\
Multi-agent frameworks~\cite{wu2024autogen,hong2024metagpt,openai2025agentssdk,langgraph} & tools defined by the developer & none & \yes & \no & \prt & \no & \no & \yes\\
\midrule
\sys{} (this design) & LLM-written shell commands per endpoint, probed before and verified after & generic agent, no AI & \yes & \yes & \yes & \yes & \yes & \yes\\
\bottomrule
\end{tabular}
\end{table*}

\section{System Design}
\label{sec:design}

Three roles use the LLM, and none of them runs on an endpoint (\figref{fig:arch}). The \emph{master planner} interprets the request. One \emph{worker} per endpoint drives that endpoint to the goal. The \emph{synthesizer} composes the answer. All three are prompts and tools inside one Python harness. The same model may play every role, and any model that writes reliable scripts and reads long outputs can be used.

\subsection{Endpoints, identity and the AI-free agent}
\label{sec:agent}

An endpoint $e$ runs an agent enrolled with a key pair. Its identity is the agent identifier $a_e$, minted at enrollment, with MAC address, IP address and host name as attributes. Only $a_e$ is a key, because addresses change with DHCP, VPNs and re-imaging, and host names are reused. As behind a network address translator, the inside identities are unstable; the harness speaks to endpoints only through identifiers that it controls.

The agent is deliberately simple. It long-polls the harness for envelopes addressed to $a_e$, checks each envelope's signature and expiry, runs the command in the named shell with the given timeout, and returns a response envelope. It records each request identifier durably before it executes the command and keeps the record, with the response, across restarts until at least the envelope's expiry. A redelivered envelope gets the stored response, or the status \st{interrupted} if the agent stopped mid-run, and is never executed again. It also runs a fixed set of \emph{collectors}, code shipped with the agent, that report the profile and live state. Collectors are deterministic and versioned, so the facts that ground the model are not themselves model-generated. The agent contains no model, no prompt and no decision logic.

\subsection{Protocol and correlation}
\label{sec:corr}

The envelope fields are listed in \tabref{tab:schema} and illustrated in \figref{fig:env} (Appendix~\ref{app:env}). Every dispatch, probes and verifications included, receives a fresh 128-bit, time-ordered request identifier \st{rid}. The harness keeps a correlation table
\begin{align*}
\mathcal{T}: (\mathit{rid},\mathit{eid}) \mapsto \langle\, &\mathit{req}, W_e, k, \mathit{kind}, h(\mathit{script}),\\
&t_{\mathrm{issue}}, t_{\mathrm{exp}}, \mathit{state}\,\rangle,
\end{align*}
where \st{req} is the operator request, $W_e$ the issuing worker, $k$ its step and $h$ a hash of the command. On a response, the harness looks up $(\mathit{rid},\mathit{eid})$:
\begin{itemize}
\item an entry in state \st{pending} is delivered to $W_e$, appended to $H_e$ and marked \st{answered};
\item an entry already \st{answered} means a duplicate, which is dropped;
\item an entry whose request has completed is a \emph{late arrival}: it is appended to $H_e$ and may trigger an addendum to the answer (\secref{sec:async});
\item no entry means an orphan, which is logged; a response whose signed \st{eid} differs from its key's \st{eid} is rejected.
\end{itemize}
Envelopes for an unreachable endpoint wait in its queue in state \st{queued} until their expiry, and are delivered in order when the agent checks in (\secref{sec:async}).

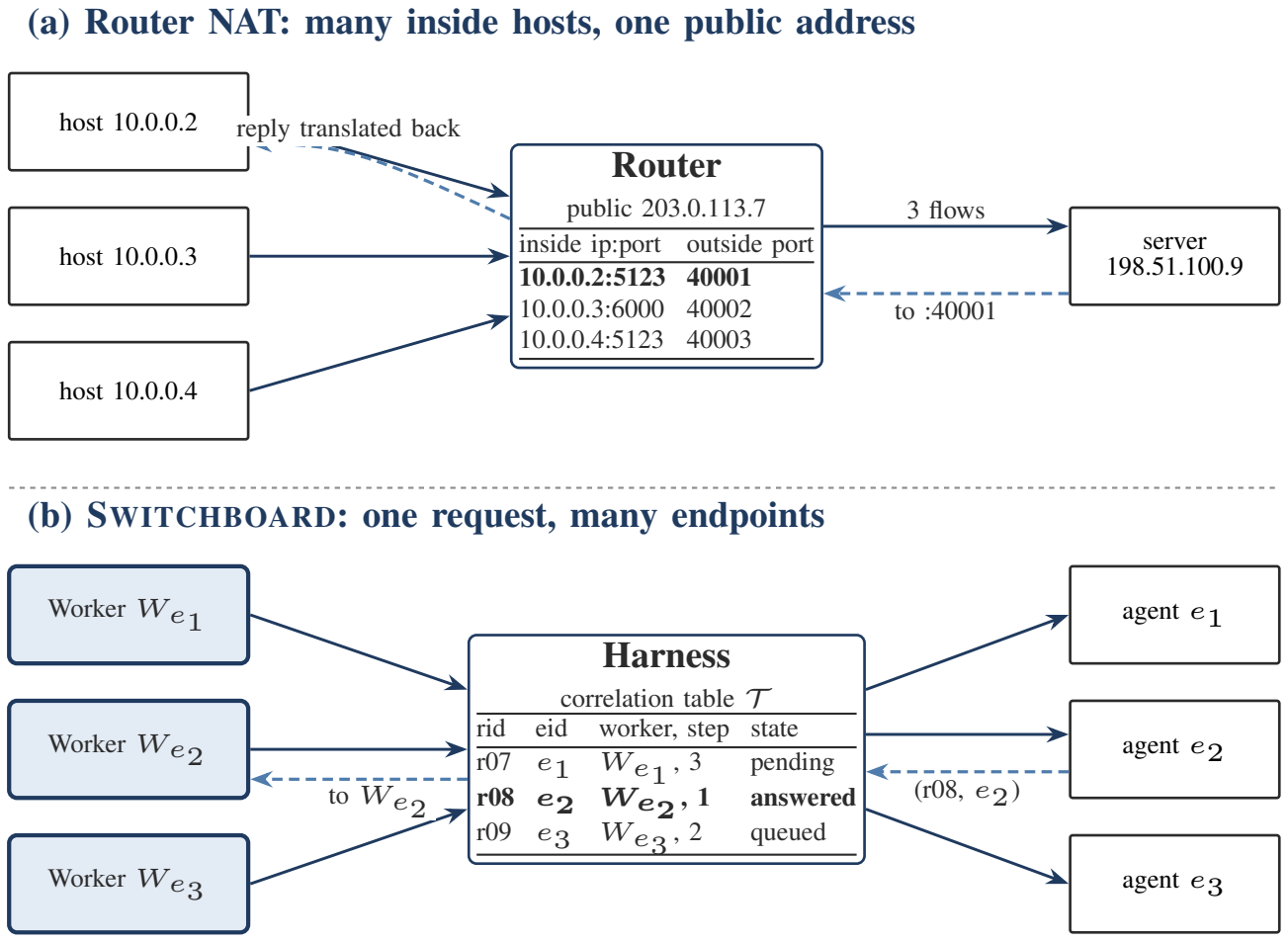
\begin{figure}[t]
\centering
\input{figures/fig_nat.tex}
\caption{The NAT analogy. (a)~A router's translation table maps replies on public ports back to inside hosts. (b)~The correlation table maps responses keyed by (rid, eid) back to the worker and record of the endpoint that produced them. The highlighted rows show one reply being routed. The direction is inverted: NAT multiplexes many hosts onto one address, while \sys{} fans one request out to many endpoints.}
\label{fig:nat}
\end{figure}

\figref{fig:nat} sets the analogy beside a router. A NAT hides many inside hosts behind one address and uses its translation table to route each inbound reply to the inside host that opened the flow~\cite{rfc3022}. \sys{} sends one request to many endpoints and uses $\mathcal{T}$ to route each reply back to the per-endpoint record that issued it: a one-to-many fan-out with per-endpoint return routing. Unlike NAT ports, identifiers are never reused, so a late reply can never be delivered to a newer flow. The analogy is an intuition; the contribution is the lifecycle above.

\subsection{Context model}
\label{sec:context}

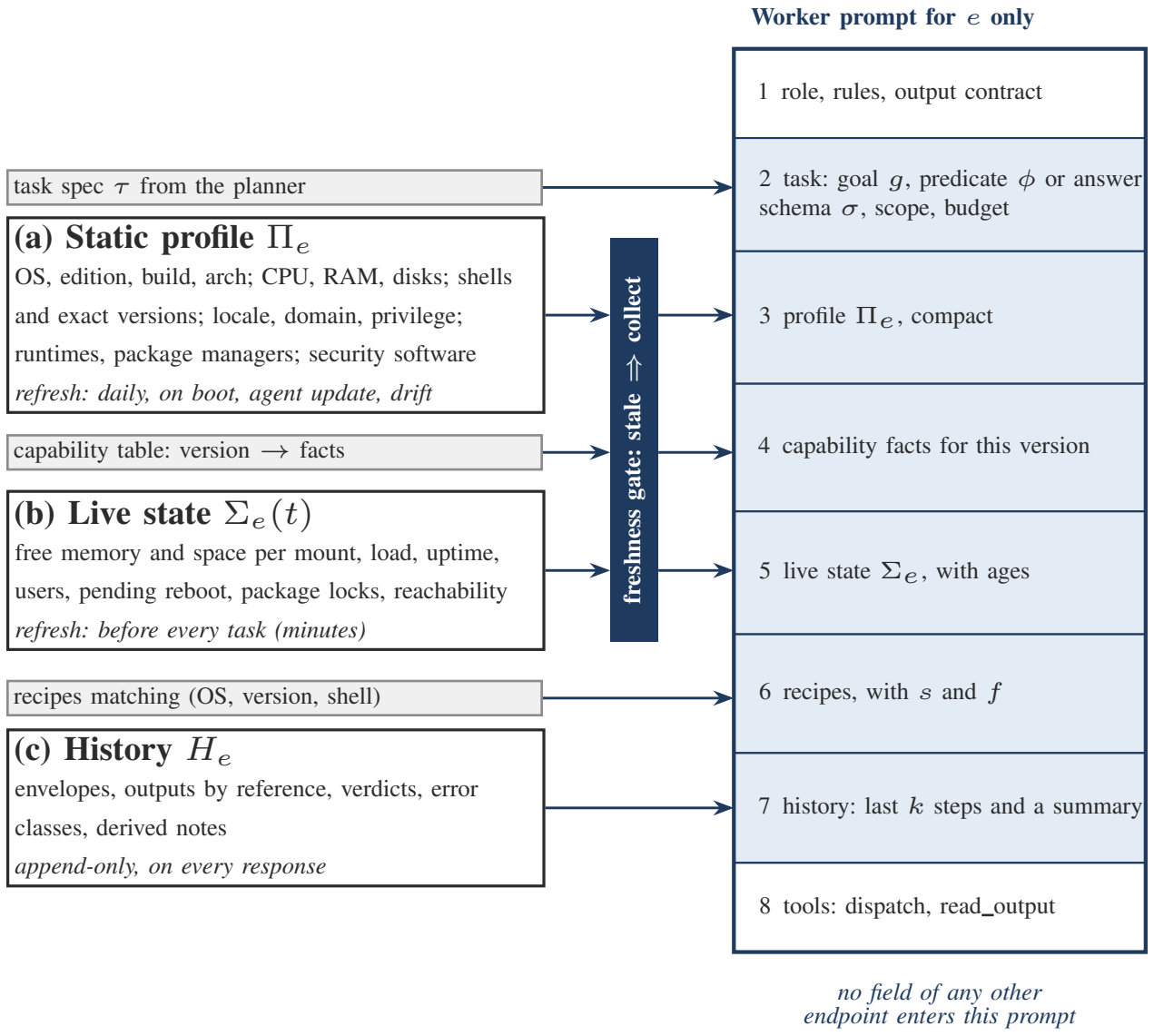
\begin{figure}[t]
\centering
\input{figures/fig_ctx.tex}
\caption{Context model. The three layers, the capability facts derived from the profile, the matching recipes and the task specification fill the sections of a prompt that belongs to one endpoint. Profile and live state pass a freshness gate; a stale field triggers a collector before the worker starts.}
\label{fig:ctx}
\end{figure}

The context of endpoint $e$ is $C_e=\langle \Pi_e, \Sigma_e, H_e\rangle$ (\figref{fig:ctx}). The \emph{static profile} $\Pi_e$ holds the operating system, edition, build and architecture; CPU, RAM and disk layout; shells with exact versions (for example Windows PowerShell~5.1 and PowerShell~7.4 side by side); locale and code page; directory membership; the privilege the agent runs with; installed runtimes and package managers (\cmd{winget}, \cmd{apt}, \cmd{dnf}, \cmd{snap}, MSI); and security software, which can block or slow installers. The \emph{live state} $\Sigma_e(t)$ holds free memory and free space per mount, load, uptime, logged-on users, pending reboot, held package locks and reachability of the harness and of repositories. Every field is stamped with its collection time. The \emph{history} $H_e$ is the ordered list of envelopes and responses for $e$, with verdicts and derived notes, such as ``\cmd{msiexec} returned 1618 here during the last patch window''.

\textbf{Freshness.} Each field class has a maximum age. Profile fields expire after a day and on boot, agent update or detected drift. Live-state fields expire after minutes and are always refreshed by a collector before a task starts. \emph{Drift} is detected when a probe contradicts the profile, for example a different build number or shell version. The harness then refreshes the profile and restarts the worker's synthesis from the new facts.

\textbf{Capability facts.} From $\Pi_e$ and a maintained table, the harness derives short, deterministic facts such as ``PowerShell 5.1: no \cmd{\&\&}, no ternary, no \cmd{-Parallel}'' or ``\cmd{winget} absent''. Version knowledge is thus encoded once, and the model does not have to recall it.

\textbf{Large outputs.} A worker's context receives only the inline part of an output. It can call \cmd{read\_output(rid, range|pattern)} to page through or search the stored copy, so a 40\,MB event-log export does not flood the context.

\subsection{Master planner and task specification}
\label{sec:planner}

The planner resolves the request into a task specification
\[
\tau = \langle g,\ T,\ \mathit{mode},\ \phi,\ \sigma,\ \mathcal{R},\ \mathit{scope},\ B,\ D,\ \mathit{stage},\ \mathit{form}\rangle .
\]
Here $g$ is the goal in words, and $T$ is the target set, resolved from the operator's selector (one endpoint, a named set, a query over profiles, or all) against the inventory. $\mathit{mode}$ is \st{read} or \st{change}. $\phi$ is the success predicate, written in a small typed language over named fields (comparisons, version order, set membership, conjunction), for example $\mathit{version}\ge V^{*}\wedge \mathit{service}=\text{running}$. For \st{read} requests, $\sigma$ is an \emph{answer schema}: the typed fields every endpoint must return, such as \st{not\_after: timestamp} and \st{thumbprint: hex}. The harness validates each read record against $\sigma$ just as it evaluates $\phi$ for changes; a schema-valid record is the read analogue of $\phi$ holding. $\mathcal{R}$ is a closed set of infeasibility reasons: \st{policy\_block}, \st{insufficient\_resource}, \st{unsupported\_platform}, \st{not\_applicable}, \st{permission}, \st{dependency} and \st{source\_unreachable}. $\mathit{scope}$ lists what workers may and may not change; ``fix the update'' does not include deleting files or changing policy. $B=(b_p,b_a,b_d)$ bounds probes, actions and drift-triggered profile refreshes per endpoint, and $D$ is the deadline. $\mathit{stage}$ is a staging policy for changes, and $\mathit{form}$ records how the operator wants the answer: a yes or no, a list with reasons, a comparison or an explanation.

The planner never guesses a fact that the harness can look up. ``The latest version'' is resolved from repository metadata through a harness tool to a concrete $V^{*}$ before any worker starts. The planner asks the operator a question only when an ambiguity would change the action and cannot be settled from the fleet's own data.

\subsection{The per-endpoint closed loop}
\label{sec:loop}

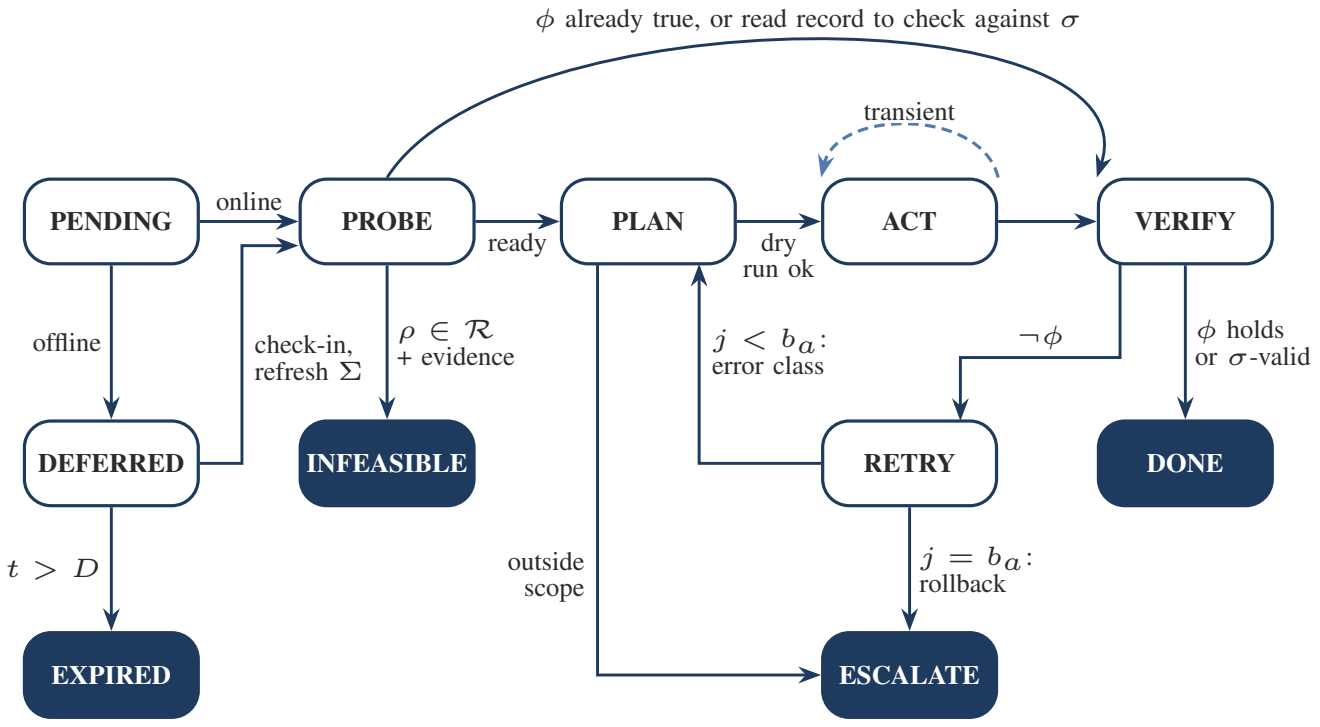
\begin{figure}[t]
\centering
\input{figures/fig_sm.tex}
\caption{Per-endpoint state machine. Dark states are terminal. A \st{read} record skips to \st{VERIFY}, where the harness validates it against the answer schema $\sigma$. Transient errors are retried by the harness inside \st{ACT} without a model call. \st{ESCALATE} returns the endpoint to the operator with its evidence, after rollback if the action changed state.}
\label{fig:sm}
\end{figure}

Each worker $W_e$ is an LLM conversation that holds $\tau$, $C_e$, capability facts and recipe matches for $e$, and nothing about any other endpoint. \algref{alg:worker} gives its loop and \figref{fig:sm} its states. Six rules make the loop dependable.

\emph{Probe before act.} The first dispatches are read-only probes of what the action needs: the command exists, the privilege suffices, the source is reachable, there is space, nothing holds a lock. Before dispatch, the scope checker below admits a probe only if every command it invokes is on a per-shell list of read-only verbs.

\emph{The harness decides success.} A worker cannot declare success. After an action a separate \st{verify} command prints a JSON object with the fields named in $\phi$, and the harness evaluates $\phi$ on it in code. An exit code of zero is recorded but is never evidence of success. Verifiers are chosen in a fixed order. First come deterministic \emph{templates} in harness code for common intents: package or file version, service state, registry or configuration value, file hash and listening port, each written per operating system and shell. Second is the verifier of a trusted recipe. Only when neither applies does a separate model call write one, apart from the action, so that a wrong belief about the machine is less likely to be copied into its check.

\emph{Infeasibility needs evidence.} A worker may end in \st{INFEASIBLE} only with a reason from $\mathcal{R}$ and the \st{rid}s of the probes that show it. The harness checks that those responses exist and belong to $e$.

\emph{Errors drive correction.} A failed dispatch returns to the worker with a deterministic error class (\st{not\_found}, \st{parse}, \st{permission}, \st{lock}, \st{network}, \st{timeout}, \st{other}) and the tail of the error stream. The harness retries transient classes (\st{lock}, \st{network}) with backoff, without a model call. Other classes go back to the model, which must change the command. The harness rejects a command whose hash, together with the observed state, equals an earlier failed attempt, so that every model step is a new attempt.

\emph{Scope is enforced by parsing.} The harness parses every command before dispatch: PowerShell with its own language parser, which yields a syntax tree~\cite{microsoft2026psparser}, and bash with a shell parser such as bashlex or a tree-sitter grammar~\cite{bashlex,treesitter}. From the tree it extracts each invoked command and its targets: paths, registry keys, services, packages and hosts. $\mathit{scope}$ is compiled into allow and deny rules over (verb, target class, target pattern), and a command is dispatched only if every invocation is allowed and none is denied. Whatever the parser cannot resolve statically is rejected by default: parse errors, \cmd{Invoke-Expression} and \cmd{eval}, encoded commands, command names built from variables, and scripts fetched at run time. Agents start shells without user profiles, so aliases and functions cannot change what a name means. The limits are real: the parser sees text, not effects. An allowed installer runs its own maintainer scripts, and a native executable may write where its arguments do not say. Parsing narrows what a model can do; it is not a sandbox.

\emph{Changes are reversible where possible.} In \st{change} mode a worker first records the pre-state with a read-only command. It then runs a dry run where the tool supports one (\cmd{apt-get -s}, \cmd{dnf --assumeno}, PowerShell \cmd{-WhatIf}), acts, and verifies. If verification still fails when the budget is spent, the worker issues a compensating rollback, as in a saga~\cite{garciamolina1987sagas}, verifies the restored pre-state, and escalates.

\begin{algorithm}[t]
\caption{Worker loop for endpoint $e$}
\label{alg:worker}
\begin{algorithmic}[1]
\footnotesize
\Require task $\tau$, context $C_e$, recipes $\rho_e$, budget $(b_p,b_a,b_d)$
\State $\Sigma_e \gets \textsc{Collect}(e)$ \Comment{fixed collector, no LLM}
\IfThen{$e$ unreachable}{\Return \st{DEFERRED}} \Comment{queued until $D$}
\For{$i \gets 1$ \textbf{to} $b_p$} \Comment{PROBE}
  \State $p \gets \textsc{LLM}(\text{probe} \mid \tau, C_e, \rho_e)$; $r \gets \textsc{Dispatch}(e,p)$
  \IfThen{$r$ contradicts $\Pi_e$}{$\Pi_e \gets \textsc{Refresh}(e)$} \Comment{$\le b_d$ times}
  \IfThen{$\mathit{mode}=\st{read}$ and $\textsc{Valid}(r,\sigma)$}{\Return \st{DONE}}
  \IfThen{$\mathit{mode}=\st{change}$ and $\textsc{Eval}(\phi, r)$}{\Return \st{DONE}}
  \IfThen{cites $\rho\in\mathcal{R}$ with evidence}{\Return \st{INFEASIBLE}}
  \IfThen{model reports ready}{\textbf{break}}
\EndFor
\State $s_0 \gets \textsc{Dispatch}(e,\textsc{PreState})$
\For{$j \gets 1$ \textbf{to} $b_a$} \Comment{PLAN, ACT, VERIFY}
  \State $a \gets \textsc{LLM}(\text{action} \mid \tau, C_e, \rho_e, H_e)$
  \IfThen{$\neg\textsc{InScope}(\textsc{Parse}(a))$}{\Return \st{ESCALATE}}
  \IfThen{$h(a,\Sigma_e)$ failed before}{reject; \textbf{continue}}
  \State $\textsc{Dispatch}(e,\textsc{DryRun}(a))$ \textbf{if} supported
  \State $r \gets \textsc{Dispatch}(e,a)$ \Comment{harness retries transients}
  \State $v \gets \textsc{Dispatch}(e,\textsc{Verifier}(\phi))$ \Comment{template, recipe, model}
  \IfThen{$\textsc{Eval}(\phi, v)$}{\textsc{Admit}$(\rho_e,a,v)$; \Return \st{DONE}}
  \State $\Sigma_e \gets \textsc{Collect}(e)$; error class of $r$ to $C_e$ \Comment{RETRY}
\EndFor
\State \textsc{Rollback}$(e, s_0)$ \textbf{if} state changed; \Return \st{ESCALATE}
\end{algorithmic}
\end{algorithm}

\subsection{Request completion, staging and asynchrony}
\label{sec:async}

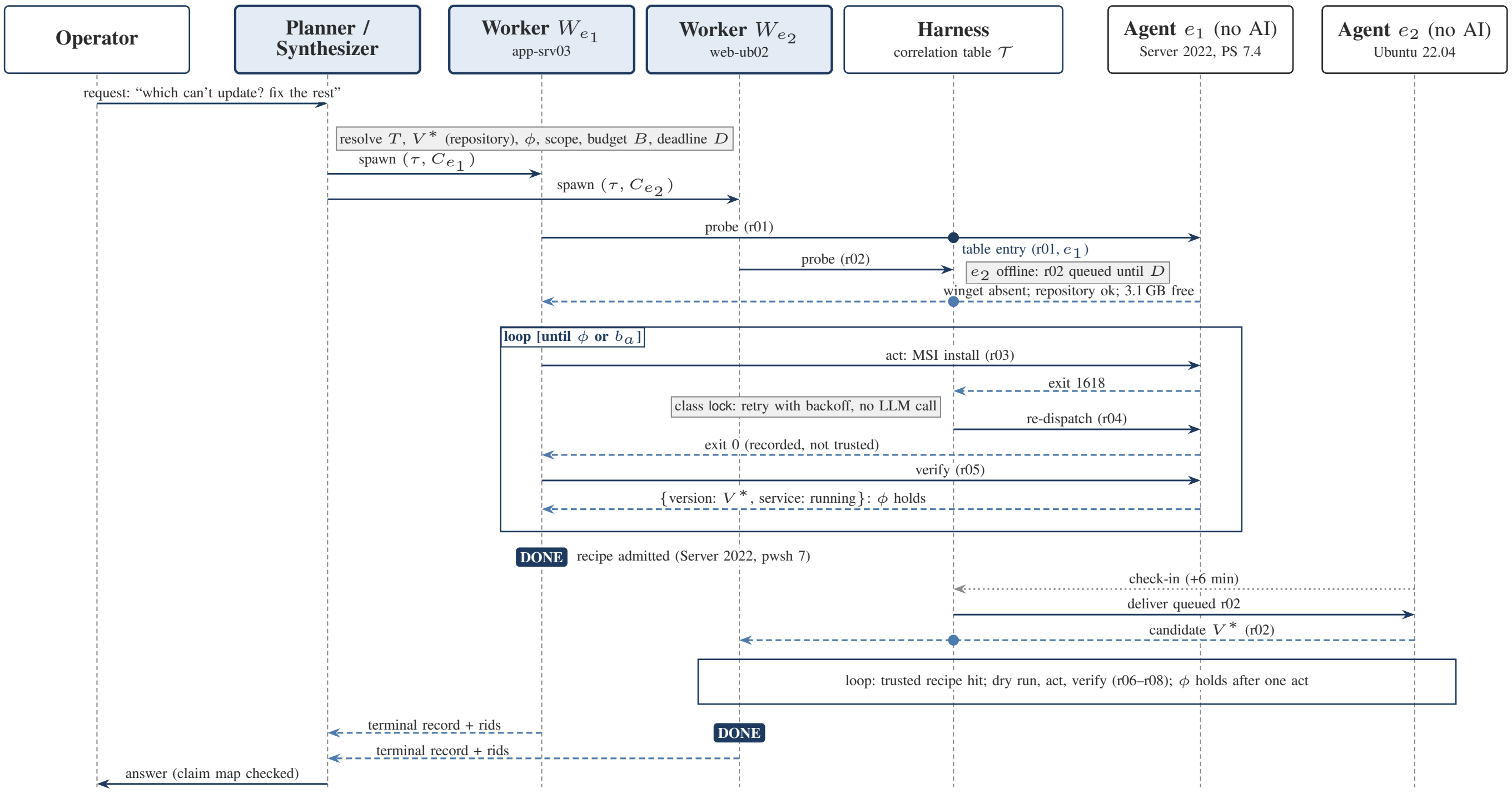
\begin{figure*}[t]
\centering
\input{figures/fig_seq.tex}
\caption{Sequence of one request. The planner fans out to one worker per endpoint. The harness registers every dispatch in the correlation table (dots) and routes each response back by (rid, eid). Worker $W_{e_1}$ loops until its predicate holds: a transient installer lock is retried by the harness without a model call, and the exit code is recorded but not trusted. Endpoint $e_2$ is offline at first; its envelope waits in a queue and is delivered when the agent checks in. Both workers' terminal records, with evidence identifiers, return to the synthesizer.}
\label{fig:seq}
\end{figure*}

A request completes when every $e\in T$ is in a terminal state, or at the deadline~$D$. At $D$ every non-terminal endpoint moves to \st{EXPIRED} and its queued envelopes are withdrawn. Offline endpoints are not dropped. Their envelopes wait in per-endpoint queues with an expiry, and when an agent checks in before $D$, its worker refreshes the live state, which is stale by construction, and starts at \st{PROBE}. A response that arrives after the request has completed is still recorded, and if it changes a claim in the answer, the synthesizer sends the operator a short addendum. \figref{fig:seq} traces one request through these steps.

For \st{change} requests the planner can stage the work: a first wave of up to $k$ endpoints per profile class, then the rest. If more than a fraction $q$ of the first wave ends in \st{ESCALATE}, the remaining workers stop before acting and the answer says why. Staging limits the damage of a systematic error without merging endpoints, since every endpoint still runs its own loop.

\subsection{Fleet-level reasoning and re-planning}
\label{sec:replan}

Workers never see each other, yet many intents concern the fleet as a whole: outliers, comparisons, relations between hosts, or a hunt narrowed step by step. These are handled one level up (\algref{alg:request}). As records arrive, the harness aggregates them in code (counts, group-bys, joins on typed fields, distributions) and shows the planner the aggregates and any records it asks for, never worker transcripts. The planner may then issue a follow-up specification $\tau_{r+1}$ with its own targets, predicate or schema, and budget. Each round starts new, isolated workers, rounds are bounded by $R_{\max}$, and every round has its own deadline before $D$. The planner may also act on records as they stream in, for example to narrow a hunt before the round ends; such a follow-up counts as a round. Cross-endpoint reasoning therefore lives only in the planner and the synthesizer, and only over structured, schema-checked records.

\begin{algorithm}[t]
\caption{Request loop with bounded re-planning}
\label{alg:request}
\begin{algorithmic}[1]
\footnotesize
\Require request $q$, inventory, rounds $R_{\max}$, deadline $D$
\State $\tau_1 \gets \textsc{Plan}(q)$; $\mathcal{A} \gets \emptyset$
\For{$r \gets 1$ \textbf{to} $R_{\max}$}
  \State start $W_e(\tau_r)$ for all $e\in T_r$, staged \Comment{\algref{alg:worker}}
  \State add each terminal record to $\mathcal{A}$ until all terminal or $t=D_r$
  \State non-terminal workers of round $r$ $\to$ \st{EXPIRED}
  \State $\Delta \gets \textsc{LLM}(\text{re-plan} \mid q, \textsc{Aggregate}(\mathcal{A}))$
  \IfThen{$\Delta=\emptyset$ or $r=R_{\max}$}{\textbf{break}}
  \State $\tau_{r+1} \gets \Delta$ \Comment{targets resolved, $\phi$ or $\sigma$ typed}
\EndFor
\State \Return $\textsc{Synthesize}(q,\mathcal{A})$ \Comment{claim map checked}
\end{algorithmic}
\end{algorithm}

\subsection{Learned recipe library}
\label{sec:recipes}

A recipe is a tuple
\[
\langle \mathit{sig}, \mathit{os}, \mathit{vers}, \mathit{shell}, \mathit{probe}, \mathit{act}, \mathit{verify}, \mathit{undo}, s, f, t_{\mathrm{last}}\rangle .
\]
The intent signature $\mathit{sig}$ is a normalized description of the goal, such as ``upgrade one named package to a version'', so that recipes generalize across packages. A recipe is \emph{admitted} only when its action made $\phi$ hold under its verifier on a real endpoint. Its success and failure counts $s$ and $f$ give a reliability estimate $(s+1)/(s+f+2)$. A recipe becomes \emph{trusted} after successes on at least $m$ distinct endpoints with no failure. It is demoted after a failure, or when a platform moves outside its version range. Retrieval tries the exact (os, version, shell) key first and then the nearest version. The worker sees the recipe and its record and adapts it instead of copying it. The library is the only channel through which one endpoint's experience reaches another, and it carries verified procedures, never raw state. The fleet thus learns per platform while each endpoint keeps its own loop.

\subsection{Answer synthesis}
\label{sec:synth}

The synthesizer receives every terminal record: state, reason, key fields and evidence \st{rid}s. It reads full transcripts only on request, through \cmd{read\_output}. It writes the answer in the form recorded in $\tau$, which may be a direct answer, a finding, a comparison or an explanation of failures. Alongside the answer it emits a hidden \emph{claim map} that ties each sentence to the endpoints and \st{rid}s that support it. Before the answer is shown, the harness checks the map. Every endpoint in $T$ must be covered, every cited \st{rid} must exist and belong to the cited endpoint, and every state named in the text must match that endpoint's terminal state in $\mathcal{T}$. If the check fails, the synthesizer is asked again with the failing items listed. The text may group endpoints (``the two Linux servers'') only as a description; the underlying records stay separate.

\section{Worked Example}
\label{sec:walk}

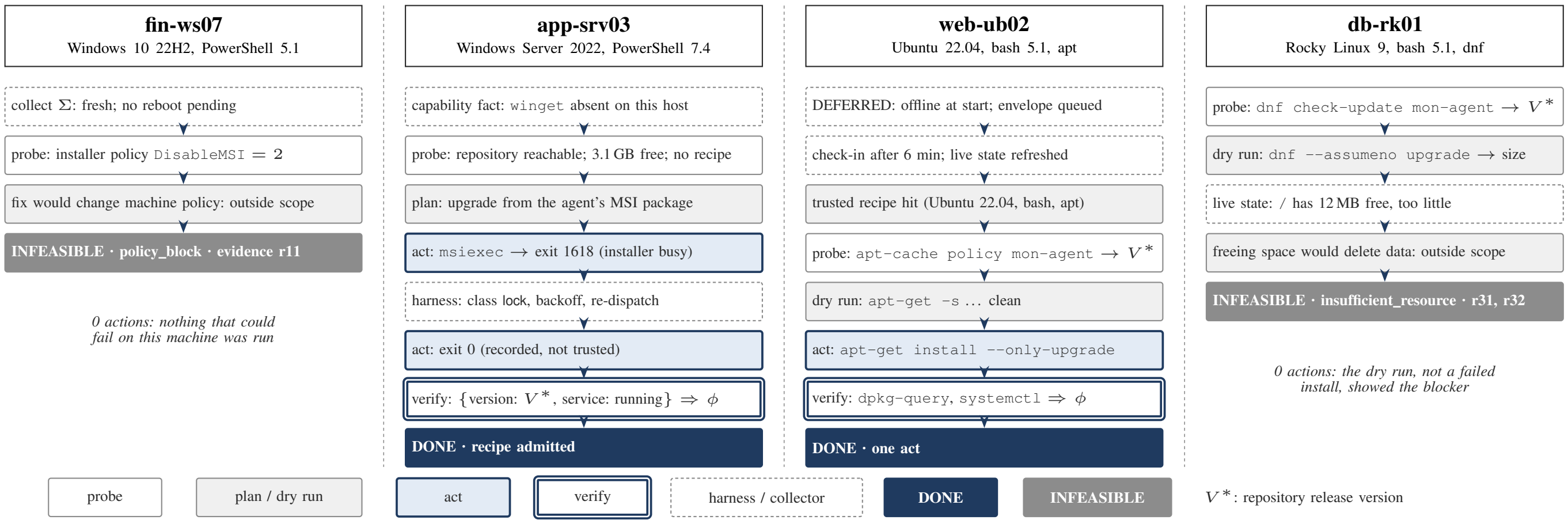
\begin{figure*}[t]
\centering
\input{figures/fig_walk.tex}
\caption{Worked example: one intent diverges into four per-endpoint procedures. Each lane is one worker loop with its own context; no lane sees another. Two endpoints are blocked, and both blockers are found by read-only probes and dry runs before any change is attempted. On app-srv03 the harness retries a transient error, and the verifier, not the exit code, decides success. On web-ub02 a late check-in and a trusted recipe give a single act.}
\label{fig:walk}
\end{figure*}

The operator types: \emph{``Which machines can't install the latest monitoring-agent update? Fix the ones that can.''} The agent is an in-house service, \cmd{mon-agent}, published as an MSI, a \cmd{.deb} and an \cmd{.rpm} in internal repositories. \figref{fig:walk} follows four endpoints.

\textbf{Planning.} The planner sets $\mathit{mode}=\st{change}$ and sets $T$ to every endpoint whose profile lists \cmd{mon-agent}. It resolves $V^{*}$ from the repository metadata. It sets $\phi$ to $\mathit{version}\ge V^{*}\wedge\mathit{service}=\text{running}$, which a template verifier checks on every platform, $\mathit{scope}$ to ``upgrade \cmd{mon-agent} only; do not change policy, delete data or reboot'', $B=(3,3,1)$ and $D=2$\,h. It records $\mathit{form}$ as ``list who cannot, with reasons; confirm fixes''.

\textbf{fin-ws07 (Windows~10, PowerShell~5.1).} The first probe reads the Windows Installer machine policy from the registry: \cmd{DisableMSI} is 2, so Windows Installer is turned off for every installation on this machine. Changing policy is outside $\mathit{scope}$, so the worker ends in \st{INFEASIBLE}(\st{policy\_block}) and cites the probe's \st{rid}. No command that could fail was run on this machine.

\textbf{app-srv03 (Server~2022, PowerShell~7.4).} The capability facts say that \cmd{winget} is absent. This is exactly where a model without per-machine context tends to write a \cmd{winget upgrade} line. There is no recipe for this platform, so after a probe confirms that the repository is reachable and that 3.1\,GB are free, the worker upgrades from the agent's MSI package. The first act returns \cmd{msiexec} exit code 1618: another installation is in progress. This is a transient class, and the harness retries with backoff without calling the model. The second attempt exits with 0, which is recorded but decides nothing. The template verifier reads the file version of the service binary and the service state and prints \st{\{"version":"V*","service":"running"\}}. $\phi$ holds, and the endpoint ends \st{DONE}. A new recipe is admitted for (Windows Server, 2022, pwsh~7).

\textbf{web-ub02 (Ubuntu~22.04, bash).} The agent is offline at the start, so the endpoint is \st{DEFERRED} and its envelope waits in the queue. The agent checks in six minutes later, and its live state is refreshed first. A trusted recipe matches. The probe (\cmd{apt-cache policy mon-agent}) shows the candidate is $V^{*}$, the dry run (\cmd{apt-get -s}) is clean, the action succeeds, and the verifier (\cmd{dpkg-query}, \cmd{systemctl is-active}) returns $V^{*}$ and \st{active}: one act.

\textbf{db-rk01 (Rocky Linux~9, bash).} The probe \cmd{dnf check-update mon-agent} shows $V^{*}$. The dry run (\cmd{dnf --assumeno upgrade}) reports the transaction size, and the live state shows 12\,MB free on the root file system, less than the transaction needs. Freeing space would delete data and is outside $\mathit{scope}$, so the worker ends \st{INFEASIBLE}(\st{insufficient\_resource}), citing both \st{rid}s.

\textbf{The answer.} The synthesizer writes in the requested form, and the harness checks the claim map against $\mathcal{T}$:

\medskip
\noindent\fbox{\parbox{0.955\columnwidth}{\small
Two machines cannot take the update. \textbf{fin-ws07}: Windows Installer is turned off by a machine policy; I did not change it. \textbf{db-rk01}: the root file system has 12\,MB free, less than the update needs; I did not delete anything. I updated the other two to $V^{*}$, and the agent is running on both. \textbf{app-srv03} needed a second attempt because another installer was running. \textbf{web-ub02} was offline at first and was updated when it reconnected. Should I free space on db-rk01, or raise the policy question for fin-ws07?}}
\medskip

The reply leads with the question asked, gives a cause per machine, and offers the out-of-scope next steps; it is not a table of statuses.

\textbf{A fleet-level follow-up.} The operator then asks: \emph{``Do any of these four hosts talk to each other?''} Round~1 is a \st{read} task with schema $\sigma=\{$\st{local\_ip}, \st{local\_port}, \st{remote\_ip}, \st{remote\_port}, \st{state}, \st{process}$\}$, one record per TCP connection, which the workers collect with \cmd{Get-NetTCPConnection} on Windows and \cmd{ss -tnp} on Linux. The harness joins \st{remote\_ip} against the inventory addresses of $T$ and finds app-srv03 connected to db-rk01 on port 5432, and no other pair. Round~2 targets only those two hosts and asks which service owns each end. The synthesizer reports the one relation, its direction and its evidence \st{rid}s. Two of $R_{\max}=3$ rounds were used, and no worker saw another endpoint's data.

\section{Properties}
\label{sec:props}

We state properties of the design under explicit assumptions. A1: request identifiers are unique. A2: envelopes and responses are authenticated, so the \st{eid} in a response is the sender's. A3: the transport delivers at least once and may duplicate or reorder. A4: every dispatch has a finite timeout, and model and harness steps take bounded time. A5: the agent records each \st{rid} durably before executing it, keeps the record across restarts until at least the envelope's expiry, and refuses expired envelopes.

\begin{proposition}[Routing correctness]
\label{prop:route}
Under A1--A3, every response to a dispatch $(\mathit{rid},e)$ is applied at most once, to the record of $W_e$ only. Under A1--A5, the command of each \st{rid} is also executed at most once on $e$.
\end{proposition}
\begin{proof}[Sketch]
By A1, $\mathcal{T}$ has exactly one entry per dispatch, created by one worker. By A2, a response can match only the entry of its true sender. The entry moves from \st{pending} to \st{answered} when the response is first applied, so a duplicate finds \st{answered} and is dropped. Reordering is harmless because entries are independent. On the endpoint, by A5 a redelivered envelope finds its \st{rid} recorded, even after a restart, and gets the stored response or \st{interrupted} instead of a second run; once the record may be dropped, the envelope has expired and is refused. Without A5, a restart between execution and response could run a command twice.
\end{proof}

\begin{proposition}[Worker termination]
\label{prop:term}
Under A4, every worker reaches a terminal state after at most $(1+c)\,\bigl(b_p + b_a(3+d) + b_d + 5\bigr)$ dispatches, where $d\le 1$ counts dry runs per act, $b_d$ bounds drift-triggered refreshes and $c$ bounds the harness retries of a transient error per dispatch, and no later than its round deadline.
\end{proposition}
\begin{proof}[Sketch]
Both loops of \algref{alg:worker} have fixed bounds, and A4 bounds each dispatch in time. A probe iteration dispatches one command. An action iteration dispatches at most a dry run, the act, the verifier and the live-state collection of line~19, that is $3+d$; a rejected repeat dispatches nothing. Drift refreshes are capped at $b_d$ and do not reset the budgets. The constant 5 counts the initial collection, the collection at check-in of a \st{DEFERRED} worker, the pre-state, and a rollback with its check. Each dispatch is retried at most $c$ times. A \st{DEFERRED} worker either checks in and enters the bounded loop or moves to \st{EXPIRED} at its deadline.
\end{proof}

\begin{proposition}[Completion and coverage]
\label{prop:complete}
Every request completes after at most $R_{\max}$ rounds, by $D$ plus one synthesis phase, and in every round $r$ each $e\in T_r$ is in exactly one terminal state. For \st{read} tasks every \st{DONE} record validates against $\sigma$. An answer is shown only if the claim map covers every endpoint of every round with consistent states and evidence.
\end{proposition}
\begin{proof}[Sketch]
\algref{alg:request} runs at most $R_{\max}$ rounds, and each round ends by its deadline through Proposition~\ref{prop:term} and the transition to \st{EXPIRED}. Exactly one terminal state holds because the state machine has no edge out of a terminal state. A read worker reaches \st{DONE} only through $\textsc{Valid}(r,\sigma)$. Coverage is the check of \secref{sec:synth}. After a bounded number of re-asks, the harness falls back to a deterministic per-endpoint listing, so an answer always exists.
\end{proof}

\begin{proposition}[Verified satisfaction, conditional]
\label{prop:sound}
If an endpoint ends in \st{DONE}, the harness observed $\phi$ true on that endpoint, in the output of a dispatch issued after the last action on it. If the verifier is faithful, that is, if the fields it prints equal the machine's state, then $g$ held on $e$ at verification time.
\end{proposition}

Proposition~\ref{prop:sound} marks where the guarantee stops: the harness ensures that a predicate was evaluated in code on fresh output, not that the verifier measures the right thing. Faithfulness is therefore bought in order of trust: deterministic templates, reviewed once and tested on injected states; verifiers of trusted recipes, which have agreed with reality on $m$ endpoints; and model-written verifiers, last. H4 measures the residual gap per tier. Nothing is claimed about the state after verification, since drift can undo any fix.

\section{Evaluation Plan}
\label{sec:eval}

No experiment has been run yet. This section fixes the protocol in advance.

\textbf{Testbed.} The testbed has 48 virtual machines in 12 profile classes: Windows~10 22H2 (PowerShell~5.1), Windows~11 (5.1 and 7), Windows Server 2016, 2019, 2022 and 2025, Ubuntu 20.04, 22.04 and 24.04, Debian~12, and Rocky Linux 8 and 9. Each class has four instances with deliberately varied state, and every trial restores snapshots. A fault injector creates the states that break scripts: held package locks, full mounts, disabled updaters, pending reboots, missing package tools, stale profiles (a profile that claims an older build) and offline windows of random length.

\textbf{Task suite.} The suite has 120 tasks in five classes: read-only questions (``which hosts have an expired certificate in the machine store''), diagnosis (``why is the time service failing on these hosts''), changes (install, update, configure, remove), evidence collection (``collect scheduled tasks created in the last 7 days, with hashes''), and cross-endpoint intents (``which host is the outlier in patch level'', ``which of these hosts talk to each other''). Read tasks declare an answer schema. Each task has a \emph{reference checker}, a program that reads the state of every target after the run, independently of \sys{}, plus a reference answer for synthesis.

\textbf{Metrics and hypotheses.} \tabref{tab:metrics} and \tabref{tab:ablate} (Appendix~\ref{app:abl}) define the metrics, linked to the hypotheses below, and the baselines and ablations. Each condition runs with two strong models, one hosted frontier model and one self-hosted open-weights model, to test the claim that the design is model-agnostic. Parameters are fixed in advance: $b_p=b_a=3$, $b_d=1$, $c=3$, $m=3$, $R_{\max}=3$, a first wave of $k=1$ endpoint per profile class, $q=0.5$, and a per-task deadline. Every task and condition runs three times to expose run-to-run variance, which is reported. Checkers are tested on injected states before use.

\textbf{Protocol at scale.} Correlation, queues and completion need no model, so they are stress-tested separately with 100 to 500 lightweight mock agents (scripted, no LLM) driven by scripted workers. A fault injector duplicates, reorders and delays deliveries, restarts agents mid-execution, and takes agents offline across the deadline. The expected values are zero mis-routed responses, zero duplicate executions (testing A5), every request completed by $D$, and a correct addendum for every late arrival that changes a claim; median and 99th-percentile completion latency are reported. The LLM experiments remain on the 48-VM testbed.

\textbf{Hypotheses.} H1: the full system's endpoint success exceeds B2 and B3, with the largest gain on profile classes that differ from the most common class. H2: rich context lowers the hallucinated-command rate relative to B3, and the profile layer accounts for most of the difference. H3: probing before acting lowers unintended changes and raises infeasibility precision. H4: trusting exit codes inflates reported success above checker-confirmed success; independent verification closes most of that gap, and the residual gap is smallest for templates and largest for model-written verifiers. H5: with the recipe library, first-attempt correctness rises over five randomized passes; without it, it does not. H6: answer fidelity is high when every claim is bound to evidence and read records are schema-checked, and it drops without either. H7: on cross-endpoint intents, re-plan rounds raise request success over a single round.

\textbf{Analysis.} We will use mixed-effects logistic regression with task and endpoint as random effects, McNemar tests for paired first-attempt outcomes, and Holm correction across H1--H7. The protocol, task suite and checkers will be released before any results.

\textbf{Threats to validity.} The authors designed the system and would otherwise write every task and checker, which can bias the suite toward what the design handles. An independent contributor who is not an author therefore writes a held-out third of the tasks and their checkers without access to the system, and results are reported separately for them. Tasks, checkers and parameters are frozen before the first run, and checkers are released. Snapshotted virtual machines are cleaner than production fleets, so the fault injector is a floor, not a model, of real disorder. Hosted models change, so model versions are pinned and recorded. Two models can show that the design is not tied to one model, not that it works with every model.

\section{Discussion}
\label{sec:disc}

\textbf{Limitations.} Correctness rests on the model and on the verifier. A strong model is assumed; a weak one will need more iterations or fail. Per-endpoint loops cost one model conversation per endpoint, so at tens of thousands of endpoints the harness would need to batch endpoints with identical profile and state into shared synthesis while keeping verification and records per endpoint; we have not designed that batching. The scope and read-only checks see command text, not effects. Some operations cannot be rolled back, such as a firmware update or a deleted log; the planner must mark these as irreversible and stage them narrowly. The predicate language covers states that can be printed as fields, not judgments such as ``the system feels slow''. Finally, the worked example was constructed to show the mechanisms. It is not evidence that they work.

\textbf{Security, briefly.} \sys{} gives a language model the power to run arbitrary commands on many machines, and the design must be judged with that in mind. The reference implementation uses mutual TLS, signed envelopes with expiry, scoping of targets by operator role, read-only mode by default, an approval step for \st{change} requests in production, and an append-only record of every envelope. Endpoint output is untrusted text that reaches a model. Per-endpoint isolation confines an injected instruction to one worker's context. The synthesizer reads every record, however, so outputs reach it only as quoted, structured fields. These measures are not evaluated here and need their own study.

\textbf{Applicability.} Beyond patching, drift and inventory, compliance and incident response gain answers whose every claim is bound to the \st{rid}, command, output hash and time that support it.

\section{Future Work}
\label{sec:future}

The first step is the evaluation of \secref{sec:eval}. After that, the open problems are batching identical endpoints in large fleets; a method that tests verifiers against injected known states before trusting them; agents for macOS and network devices; sharing recipe libraries across organizations without sharing any state; and a formal treatment of staging policies as sequential tests.

\section{Conclusion}
\label{sec:concl}

Fleet operators speak in intents; fleets answer in platform-specific detail. In \sys{} a strong model writes commands per machine, generic agents only execute them, a correlation table keeps every reply attached to its machine, and closed loops believe nothing until it is verified. Its central claim, that fresh context per machine plus harness verification turns one intent into correct action on many different machines, is testable, and \secref{sec:eval} sets out how.

\section*{AI-Assistance Declaration}
Parts of the literature search, reference verification, figure code and drafting of this paper were produced with AI assistance (Anthropic Claude). The first author originated the idea and the architecture. The authors reviewed every statement and are responsible for the content.

\bibliographystyle{IEEEtran}
\bibliography{refs}

\appendices

\section{Envelope schema and example}
\label{app:env}

\begin{table}[H]
\caption{Envelope fields (C: command, R: response)}
\label{tab:schema}
\centering\footnotesize
\setlength{\tabcolsep}{3pt}
\begin{tabular}{@{}>{\raggedright\arraybackslash}p{1.85cm}c>{\raggedright\arraybackslash}p{5.55cm}@{}}
\toprule
Field & Dir & Meaning\\
\midrule
\st{rid} & C,R & 128-bit, time-ordered, unique per dispatch, never reused\\
\st{eid} & C,R & agent identifier; must match the signing key\\
\st{req}, \st{step} & C & operator request; worker step number\\
\st{kind} & C & \st{collect}, \st{probe}, \st{dryrun}, \st{act}, \st{verify}, \st{rollback}\\
\st{shell} & C & shell name and minimum version required\\
\st{script} & C & command text; its hash is kept in $\mathcal{T}$\\
\st{timeout\_s}, \st{expires} & C & run limit; the agent discards expired envelopes\\
\st{out} & C & output format (text or JSON) and inline size limit\\
\st{status}, \st{exit} & R & completed, timeout, rejected or error; exit code, recorded but never proof of success\\
\st{shell\_seen} & R & shell and version actually used (drift check)\\
\st{stdout}, \st{stderr\_tail} & R & inline output; tail of the error stream\\
\st{out\_sha256}, \st{spill} & R & hash of the full output; reference to the stored copy\\
\st{started}, \st{ended} & R & agent clock times\\
\st{sig} & C,R & signature over all other fields\\
\bottomrule
\end{tabular}
\end{table}

\figref{fig:env} shows a command envelope and its response from the worked example (values illustrative). The response carries exit code 0, which is recorded but decides nothing.

\begin{figure}[H]
\begin{lstlisting}[style=json]
{"v":1, "rid":"01JF8Q3T7V-0004", "eid":"ag-7c41",
 "req":"R-2291", "step":3, "kind":"act",
 "shell":{"name":"pwsh","min":"7.2"},
 "script":"Start-Process msiexec -Wait -PassThru ...",
 "timeout_s":900, "expires":"2026-12-16T12:00Z",
 "out":{"format":"json","max_inline_kb":64},
 "sig":"ed25519:..."}
\end{lstlisting}
\begin{lstlisting}[style=json]
{"v":1, "rid":"01JF8Q3T7V-0004", "eid":"ag-7c41",
 "status":"completed", "exit":0, "dur_ms":48211,
 "shell_seen":{"name":"pwsh","ver":"7.4.6"},
 "stdout":"", "stderr_tail":"",
 "out_sha256":"9f2c...", "spill":null,
 "started":"...", "ended":"...", "sig":"ed25519:..."}
\end{lstlisting}
\caption{Command envelope (top) and response envelope (bottom) for the second install attempt on app-srv03. Success was decided by the separate verify dispatch that followed, which returned \st{\{"version":"V*","service":"running"\}}.}
\label{fig:env}
\end{figure}

\section{Metrics, baselines and ablations}
\label{app:abl}

\begin{table}[H]
\caption{Metrics and the hypotheses they test}
\label{tab:metrics}
\centering\footnotesize
\setlength{\tabcolsep}{3pt}
\begin{tabular}{@{}>{\raggedright\arraybackslash}p{2.05cm}>{\raggedright\arraybackslash}p{4.7cm}c@{}}
\toprule
Metric & Definition & H\\
\midrule
Endpoint success & reference checker passes on the endpoint after the run & 1\\
Request success & every target correct: done, or correctly reported infeasible & 1\\
Iterations to success & action attempts until $\phi$ holds & 1, 5\\
First-attempt correctness & first action command satisfies the checker & 2, 5\\
Hallucinated-command rate & commands invoking a binary, cmdlet, flag or package absent on that endpoint (error class plus inventory check) & 2\\
Infeasibility precision & reported reasons that the checker confirms & 3\\
Unintended change rate & state changes outside scope, by snapshot diff & 3\\
Success inflation & reported minus checker-confirmed success & 4\\
Answer fidelity & claim-level precision and recall against checker records; two blind raters & 6\\
Cross-endpoint success & cross-endpoint tasks answered correctly & 7\\
Late coverage, time & late endpoints handled; time to completion & \nd\\
Mis-routing, duplicate runs & scale test counts; expected 0 & \nd\\
\bottomrule
\end{tabular}
\end{table}

\begin{table}[H]
\caption{Baselines and ablations}
\label{tab:ablate}
\centering\footnotesize
\setlength{\tabcolsep}{3pt}
\begin{tabular}{@{}p{0.55cm}>{\raggedright\arraybackslash}p{4.1cm}>{\raggedright\arraybackslash}p{2.15cm}@{}}
\toprule
ID & Condition & Tests\\
\midrule
B1 & expert scripts or Ansible playbooks per task & reliability reference; authoring time\\
B2 & single-context LLM; host list with OS names; no loop & H1, H2\\
B3 & per-endpoint loops; host name and OS family only & H1, H2\\
\midrule
A1 & full system without live state $\Sigma$ & H1\\
A2 & without history $H$ & H1, H5\\
A3 & without probes (act first) & H3\\
A4 & exit codes trusted; no verifier & H4\\
A5 & without recipe library & H5\\
A6 & without error classes and no-repeat rule & H1\\
A7 & without claim-map check & H6\\
A8 & single round, no re-planning & H7\\
A9 & read answers as free text, no $\sigma$ & H6\\
A10 & model-written verifiers only, no templates & H4\\
\bottomrule
\end{tabular}
\end{table}

\end{document}

%% file: figures/styles.tex
\definecolor{sbnavy}{HTML}{1F3A5F}
\definecolor{sbsteel}{HTML}{4F7CAC}
\definecolor{sbpale}{HTML}{E3EBF5}
\definecolor{sbgray}{HTML}{F0F0F0}
\definecolor{sbmid}{HTML}{8C8C8C}
\definecolor{sbdark}{HTML}{2B2B2B}
\tikzset{
  sbbox/.style={draw=sbnavy,rounded corners=1.5pt,fill=white,align=center,inner sep=2pt,text=sbdark,line width=0.5pt},
  sbllm/.style={sbbox,fill=sbpale,line width=0.8pt},
  sbstore/.style={draw=sbmid,fill=sbgray,align=center,inner sep=2pt,text=sbdark,line width=0.5pt},
  sbagent/.style={draw=sbdark,fill=white,align=center,inner sep=2pt,rounded corners=0.5pt,line width=0.5pt},
  sbcmd/.style={-{Stealth[length=1.5mm,width=1.1mm]},draw=sbnavy,line width=0.55pt},
  sbresp/.style={-{Stealth[length=1.5mm,width=1.1mm]},draw=sbsteel,line width=0.6pt,dash pattern=on 2pt off 1.2pt},
  sbfeed/.style={-{Stealth[length=1.5mm,width=1.1mm]},draw=sbmid,line width=0.55pt,dash pattern=on 0.6pt off 1pt},
  sbstep/.style={circle,fill=sbnavy,text=white,inner sep=0.4pt,minimum size=3.2mm,font=\tiny\bfseries},
  sblbl/.style={font=\tiny,text=sbdark,fill=white,inner sep=0.6pt},
}

%% file: figures/fig_arch.tex
\begin{tikzpicture}[x=0.985mm,y=0.985mm,font=\scriptsize]
\begin{scope}[on background layer]
\fill[sbgray!45,rounded corners=3pt] (24,7.5) rectangle (139,-66);
\draw[sbnavy,dash pattern=on 3pt off 1.5pt,rounded corners=3pt] (24,7.5) rectangle (139,-66);
\end{scope}
\node[anchor=north west,font=\scriptsize\bfseries,text=sbnavy] at (25,7) {Harness: Python control loop with tools};
\node[sbbox,minimum width=19mm,minimum height=16mm] (op) at (10.5,-12) {\textbf{Operator}\\[1pt]chat interface\\[2pt]{\tiny ask, instruct or}\\[-1pt]{\tiny command: one,}\\[-1pt]{\tiny a set, or all}};
\node[sbllm,minimum width=28mm,minimum height=14mm] (pl) at (44,-10) {\textbf{Master planner} (LLM)\\[1pt]intent $\rightarrow$ task spec $\tau_r$\\[1pt]{\tiny targets, predicate $\phi$ or}\\[-1pt]{\tiny answer schema $\sigma$, scope, budget}};
\node[sbllm,minimum width=28mm,minimum height=14mm] (sy) at (44,-34) {\textbf{Synthesizer} (LLM)\\[1pt]answer in the asked form\\[1pt]{\tiny claim map bound to evidence,}\\[-1pt]{\tiny coverage check by harness}};

\node[sbllm,minimum width=29mm,minimum height=8.5mm] (w1) at (83,-4) {\textbf{Worker} $W_{e_1}$\\[0pt]{\tiny own context $\langle\Pi,\Sigma,H\rangle_{e_1}$}};
\node[sbllm,minimum width=29mm,minimum height=8.5mm] (w2) at (83,-14.5) {\textbf{Worker} $W_{e_2}$\\[0pt]{\tiny own context $\langle\Pi,\Sigma,H\rangle_{e_2}$}};
\node at (83,-22.3) {$\vdots$};
\node[sbllm,minimum width=29mm,minimum height=8.5mm] (wn) at (83,-31) {\textbf{Worker} $W_{e_n}$\\[0pt]{\tiny own context $\langle\Pi,\Sigma,H\rangle_{e_n}$}};
\node[sbbox,minimum width=29mm,inner sep=1.5pt] (ct) at (122.5,-10) {\textbf{Correlation table}\\[-0.5pt]{\tiny NAT-style return routing}\\[1pt]
{\tiny\begin{tabular}{@{}l@{\hspace{3pt}}l@{\hspace{3pt}}l@{\hspace{3pt}}l@{}}
\hline
rid & eid & worker, step & state\\\hline
r07 & e1 & $W_{e_1}$, 3 & pending\\
r08 & e2 & $W_{e_2}$, 1 & answered\\
r09 & e4 & $W_{e_4}$, 2 & queued\\\hline
\end{tabular}}};
\node[sbbox,minimum width=29mm,minimum height=8mm] (q) at (122.5,-31) {\textbf{Per-endpoint queues}\\[0pt]{\tiny expiry; catch-up for late agents}};
\node[sbstore,minimum width=23mm,minimum height=9mm,fill=white] (pi) at (40,-56) {\textbf{Static profile} $\Pi$\\[0pt]{\tiny OS, build, shells, pkg mgrs}};
\node[sbstore,minimum width=23mm,minimum height=9mm,fill=white] (sg) at (64.5,-56) {\textbf{Live state} $\Sigma$\\[0pt]{\tiny disk, load, users, locks}};
\node[sbstore,minimum width=23mm,minimum height=9mm,fill=white] (hh) at (89,-56) {\textbf{History} $H$\\[0pt]{\tiny appended per response}};
\begin{scope}[on background layer]
\node[draw=sbnavy,fill=white,rounded corners=2pt,fit={(w1)(wn)(83,-40.8)},inner xsep=1.8mm,inner ysep=1.2mm] (pool) {};
\node[draw=sbmid,fill=sbgray,rounded corners=1.5pt,fit=(pi)(sg)(hh),inner xsep=2pt,inner ysep=2pt,yshift=2mm,minimum height=15mm] (cs) {};
\end{scope}
\node[font=\scriptsize\bfseries,text=sbdark,anchor=north west] at ($(cs.north west)+(0.5,-0.3)$) {Context store (three layers, per endpoint)};
\node[sbstore,minimum width=29mm,minimum height=13mm] (rl) at (122.5,-54) {\textbf{Recipe library}\\[1pt]{\tiny key: (OS, version, shell)}\\[-1pt]{\tiny verified commands only}\\[-1pt]{\tiny reliability $(s{+}1)/(s{+}f{+}2)$}};
\fill[sbnavy] (143,2.5) rectangle (147.5,-62);
\node[rotate=90,text=white,font=\tiny\bfseries] at (145.25,-29.5) {Transport: mTLS, long-poll, signed envelopes, at-least-once};
\node[sbagent,minimum width=29mm,minimum height=10.5mm] (a1) at (166.5,-2) {\textbf{Agent} (no AI)\\[0pt]{\tiny Windows 10, PowerShell 5.1}\\[-1pt]{\tiny run shell; collectors}};
\node[sbagent,minimum width=29mm,minimum height=10.5mm] (a2) at (166.5,-15) {\textbf{Agent} (no AI)\\[0pt]{\tiny Server 2022, PowerShell 7.4}\\[-1pt]{\tiny run shell; collectors}};
\node[sbagent,minimum width=29mm,minimum height=10.5mm] (a3) at (166.5,-28) {\textbf{Agent} (no AI)\\[0pt]{\tiny Ubuntu 22.04, bash 5.1}\\[-1pt]{\tiny run shell; collectors}};
\node[sbagent,minimum width=29mm,minimum height=10.5mm] (a4) at (166.5,-41) {\textbf{Agent} (no AI)\\[0pt]{\tiny Rocky Linux 9, bash 5.1}\\[-1pt]{\tiny run shell; collectors}};
\node[font=\tiny,text=sbdark,align=center] at (166.5,-52.5) {mixed fleet $e_1,\dots,e_4$\\[-1pt]identity: agent ID (key),\\[-1pt]MAC, IP, host name};
\draw[sbcmd] (op.east|-pl.west) -- node[sblbl,above=0.5pt]{request} (pl.west);
\draw[sbcmd] (sy.west) -| node[sblbl,pos=0.75,left=0.5pt]{answer} (op.south);
\draw[sbcmd] (pl.east) -- (w1.west);
\draw[sbcmd] (pl.east) -- (w2.west);
\draw[sbcmd] (pl.east) -- (wn.west);
\draw[sbcmd] (pool.east|-0,-6) -- node[sblbl,above=0.8pt]{commands} (ct.west|-0,-6);
\draw[sbcmd] (ct.south) -- (q.north);
\draw[sbcmd] (q.east) -- (143,-31);
\draw[sbcmd] (147.5,-2) -- (a1.west);
\draw[sbcmd] (147.5,-15) -- (a2.west);
\draw[sbcmd] (147.5,-28) -- (a3.west);
\draw[sbcmd] (147.5,-41) -- (a4.west);
\draw[sbresp] (143,-10) -- (ct.east);
\draw[sbresp] (ct.west|-0,-17) -- node[sblbl,below=0.8pt,align=center]{responses\\[-1pt]to $W_e$ by\\[-1pt]$(\mathit{rid},\mathit{eid})$} (pool.east|-0,-17);
\draw[sbcmd] (pool.west|-sy.east) -- (sy.east);
\node[sblbl,align=center,anchor=south] at (62.2,-33.2) {terminal\\[-1pt]records};
\draw[sbcmd] (sy.north) -- (pl.south);
\node[sblbl,align=left,anchor=west] at (45.2,-22) {re-plan over\\[-1pt]records: $\tau_{r+1}$,\\[-1pt]$r<R_{\max}$};
\draw[sbcmd] (cs.north-|wn.south) -- node[sblbl,right=1pt,pos=0.45]{context of $e$ only} (pool.south-|wn.south);
\node[font=\tiny\itshape,text=sbnavy] at (83,-38.8) {one isolated LLM loop per endpoint};
\draw[sbcmd,{Stealth[length=1.5mm,width=1.1mm]}-{Stealth[length=1.5mm,width=1.1mm]}] (pool.east|-0,-39.5) -| (rl.north);
\node[sblbl,anchor=south west] at (100.5,-39.1) {retrieve / admit};
\draw[sbfeed] (145.25,-62) |- node[sblbl,pos=0.72,above=0.5pt]{collectors on agents: profile and live state (deterministic code, no LLM)} (64.5,-64.3) -- (sg.south);
\node[sbstep] at (20.5,-2.5) {1};
\node[sbstep] at (66,-18.2) {2};
\node[sbstep] at (103.5,-2.6) {3};
\node[sbstep] at (140.3,-35.5) {4};
\node[sbstep] at (140.5,-6.5) {5};
\node[sbstep] at (104,-11.5) {6};
\node[sbstep] at (62.6,-38) {7};
\node[sbstep] at (17.3,-27) {8};
\node[sbstep] at (115.5,-43.5) {9};
\node[sbstep] at (40.6,-22) {R};
\end{tikzpicture}

%% file: figures/fig_nat.tex
\begin{tikzpicture}[x=1mm,y=1mm,font=\scriptsize,
  h/.style={sbagent,minimum width=16mm,minimum height=6.5mm,font=\tiny},
  w/.style={sbllm,minimum width=16mm,minimum height=6.5mm,font=\tiny},
  hdr/.style={font=\scriptsize\bfseries,text=sbnavy,anchor=west},
  capn/.style={font=\tiny,text=sbdark,align=center,text width=84mm}]
\node[hdr] at (0,6.5) {(a) Router NAT: many inside hosts, one public address};
\node[h] (h1) at (8,0) {host 10.0.0.2};
\node[h] (h2) at (8,-9) {host 10.0.0.3};
\node[h] (h3) at (8,-18) {host 10.0.0.4};
\node[sbbox,inner sep=1.5pt] (rt) at (44,-9) {\textbf{Router}\\[-0.5pt]{\tiny public 203.0.113.7}\\[1pt]
{\tiny\begin{tabular}{@{}l@{\hspace{4pt}}l@{}}
\hline
inside ip:port & outside port\\\hline
\textbf{10.0.0.2:5123} & \textbf{40001}\\
10.0.0.3:6000 & 40002\\
10.0.0.4:5123 & 40003\\\hline
\end{tabular}}};
\node[h,minimum width=14mm] (sv) at (78,-9) {server\\[-1pt]198.51.100.9};
\draw[sbcmd] (h1.east) -- (rt.west|-0,-5);
\draw[sbcmd] (h2.east) -- (rt.west|-0,-9);
\draw[sbcmd] (h3.east) -- (rt.west|-0,-13);
\draw[sbcmd] (rt.east|-0,-7) -- node[sblbl,above=0.6pt]{3 flows} (sv.west|-0,-7);
\draw[sbresp] (sv.west|-0,-11.5) -- node[sblbl,below=0.6pt]{to :40001} (rt.east|-0,-11.5);
\draw[sbresp] (rt.west|-0,-6.5) .. controls (24,-2) and (22,-1.5) .. node[sblbl,pos=0.55,above=1.2pt]{reply translated back} (h1.east|-0,-1.5);
\begin{scope}[yshift=-33mm]
\node[hdr] at (0,6.5) {(b) \textsc{Switchboard}: one request, many endpoints};
\node[w] (w1) at (8,0) {Worker $W_{e_1}$};
\node[w] (w2) at (8,-9) {Worker $W_{e_2}$};
\node[w] (w3) at (8,-18) {Worker $W_{e_3}$};
\node[sbbox,inner sep=1.5pt] (hc) at (44,-9) {\textbf{Harness}\\[-0.5pt]{\tiny correlation table $\mathcal{T}$}\\[1pt]
{\tiny\begin{tabular}{@{}l@{\hspace{4pt}}l@{\hspace{4pt}}l@{\hspace{4pt}}l@{}}
\hline
rid & eid & worker, step & state\\\hline
r07 & $e_1$ & $W_{e_1}$, 3 & pending\\
\textbf{r08} & $\boldsymbol{e_2}$ & $\boldsymbol{W_{e_2}}$\textbf{, 1} & \textbf{answered}\\
r09 & $e_3$ & $W_{e_3}$, 2 & queued\\\hline
\end{tabular}}};
\node[h,minimum width=14mm] (a1) at (78,0) {agent $e_1$};
\node[h,minimum width=14mm] (a2) at (78,-9) {agent $e_2$};
\node[h,minimum width=14mm] (a3) at (78,-18) {agent $e_3$};
\draw[sbcmd] (w1.east) -- (hc.west|-0,-5);
\draw[sbcmd] (w2.east) -- (hc.west|-0,-9);
\draw[sbcmd] (w3.east) -- (hc.west|-0,-13);
\draw[sbcmd] (hc.east|-0,-5) -- (a1.west);
\draw[sbcmd] (hc.east|-0,-8) -- (a2.west|-0,-8);
\draw[sbcmd] (hc.east|-0,-13) -- (a3.west);
\draw[sbresp] (a2.west|-0,-10.5) -- node[sblbl,below=0.6pt]{(r08, $e_2$)} (hc.east|-0,-10.5);
\draw[sbresp] (hc.west|-0,-11) -- node[sblbl,below=0.4pt,pos=0.4]{to $W_{e_2}$} (w2.east|-0,-11);
\end{scope}
\draw[sbmid,line width=0.4pt,dash pattern=on 1pt off 1pt] (0,-24.5) -- (85,-24.5);
\end{tikzpicture}

%% file: figures/fig_ctx.tex
\begin{tikzpicture}[x=1mm,y=1mm,font=\scriptsize,
  lay/.style={sbstore,fill=white,text width=38mm,align=flush left,inner sep=1.5pt,anchor=west,line width=0.6pt,draw=sbdark},
  aux/.style={sbstore,text width=38mm,align=flush left,inner sep=1.3pt,anchor=west,font=\tiny},
  sec/.style={draw=sbnavy,fill=white,minimum width=30mm,text width=28mm,align=flush left,minimum height=6.2mm,font=\tiny,inner sep=1pt,anchor=north west,text=sbdark},
  secd/.style={sec,fill=sbpale}]
\node[aux] (tau) at (0,-3.1) {task spec $\tau$ from the planner};
\node[lay] (pi) at (0,-12.4) {\textbf{(a) Static profile} $\Pi_e$\\[-0.5pt]{\tiny OS, edition, build, arch; CPU, RAM, disks; shells and exact versions; locale, domain, privilege; runtimes, package managers; security software}\\[0pt]{\tiny\itshape refresh: daily, on boot, agent update, drift}};
\node[aux] (cap) at (0,-22.4) {capability table: version $\rightarrow$ facts};
\node[lay] (sg) at (0,-31.0) {\textbf{(b) Live state} $\Sigma_e(t)$\\[-0.5pt]{\tiny free memory and space per mount, load, uptime, users, pending reboot, package locks, reachability}\\[0pt]{\tiny\itshape refresh: before every task (minutes)}};
\node[aux] (rec) at (0,-40.3) {recipes matching (OS, version, shell)};
\node[lay] (hh) at (0,-48.3) {\textbf{(c) History} $H_e$\\[-0.5pt]{\tiny envelopes, outputs by reference, verdicts, error classes, derived notes}\\[0pt]{\tiny\itshape append-only, on every response}};
\fill[sbnavy] (44,-6.8) rectangle (47.5,-36.2);
\node[rotate=90,text=white,font=\tiny\bfseries] at (45.75,-21.5) {freshness gate: stale $\Rightarrow$ collect};
\node[font=\tiny\bfseries,text=sbnavy,anchor=south west] at (53,7.2) {Worker prompt for $e$ only};
\foreach \top/\bot/\fil/\txt in {
  7/0.5/white/{1\enspace role, rules, output contract},
  0.5/-7.75/sbpale/{2\enspace task: goal $g$, predicate $\phi$ or answer schema $\sigma$, scope, budget},
  -7.75/-17.4/sbpale/{3\enspace profile $\Pi_e$, compact},
  -17.4/-26.7/sbpale/{4\enspace capability facts for this version},
  -26.7/-35.65/sbpale/{5\enspace live state $\Sigma_e$, with ages},
  -35.65/-44.3/sbpale/{6\enspace recipes, with $s$ and $f$},
  -44.3/-52.3/sbpale/{7\enspace history: last $k$ steps and a summary},
  -52.3/-58.8/white/{8\enspace tools: dispatch, read\_output}} {
  \draw[draw=sbnavy,fill=\fil,line width=0.4pt] (53,\top) rectangle (83,\bot);
  \node[font=\tiny,text=sbdark,text width=28mm,align=flush left,anchor=west] at (53.6,{(\top+\bot)/2}) {\txt};
}
\draw[sbnavy,line width=0.8pt] (53,7) rectangle (83,-58.8);
\draw[sbcmd] (tau.east) -- (53,-3.1);
\draw[sbcmd] (pi.east) -- (44,-12.4); \draw[sbcmd] (47.5,-12.4) -- (53,-12.4);
\draw[sbcmd] (cap.east) -- (44,-22.4); \draw[sbcmd] (47.5,-22.4) -- (53,-22.4);
\draw[sbcmd] (sg.east) -- (44,-31.0); \draw[sbcmd] (47.5,-31.0) -- (53,-31.0);
\draw[sbcmd] (rec.east) -- (53,-40.3);
\draw[sbcmd] (hh.east) -- (53,-48.3);
\node[font=\tiny\itshape,text=sbnavy,align=center,anchor=north] at (68,-59.8) {no field of any other\\[-1pt]endpoint enters this prompt};
\end{tikzpicture}

%% file: figures/fig_sm.tex
\begin{tikzpicture}[x=0.96mm,y=1mm,font=\scriptsize,
  s/.style={draw=sbnavy,rounded corners=5pt,fill=white,inner sep=1pt,minimum height=5.6mm,minimum width=11.5mm,font=\tiny\bfseries,text=sbdark,line width=0.6pt},
  t/.style={s,fill=sbnavy,text=white},
  el/.style={font=\tiny,text=sbdark,inner sep=0.6pt,fill=white}]
\node[s] (pend) at (6,0) {PENDING};
\node[s] (prb)  at (25,0) {PROBE};
\node[s] (pln)  at (43,0) {PLAN};
\node[s] (act)  at (61,0) {ACT};
\node[s] (ver)  at (80,0) {VERIFY};
\node[s] (def)  at (6,-16) {DEFERRED};
\node[t] (inf)  at (25,-16) {INFEASIBLE};
\node[s] (rty)  at (61,-16) {RETRY};
\node[t] (done) at (80,-16) {DONE};
\node[t] (exp)  at (6,-30) {EXPIRED};
\node[t] (esc)  at (61,-30) {ESCALATE};
\draw[sbcmd] (pend) -- node[el,above=1.2pt]{online} (prb);
\draw[sbcmd] (prb) -- node[el,below=1.2pt]{ready} (pln);
\draw[sbcmd] (pln) -- node[el,below=1.2pt,align=center]{dry\\[-1pt]run ok} (act);
\draw[sbcmd] (act) -- (ver);
\draw[sbcmd] (pend) -- node[el,left=1pt]{offline} (def);
\draw[sbcmd] (def.east) -- (15,-16) -- (15,-1.6) -- (prb.west|-0,-1.6);
\node[el,anchor=west,align=left] at (15.6,-9) {check-in,\\[-1pt]refresh $\Sigma$};
\draw[sbcmd] (def) -- node[el,left=1pt]{$t>D$} (exp);
\draw[sbcmd] (prb) -- node[el,right=1pt,align=left]{$\rho\in\mathcal{R}$\\[-1pt]+ evidence} (inf);
\draw[sbcmd] (prb.north) .. controls (33,15) and (78,15) .. node[el,pos=0.5,above=0.5pt]{$\phi$ already true, or read record to check against $\sigma$} (ver.north west);
\draw[sbcmd] (ver) -- node[el,right=1pt,align=left]{$\phi$ holds\\[-1pt]or $\sigma$-valid} (done);
\draw[sbcmd] (75.5,-2.8) -- (75.5,-9) -- (64.5,-9) -- (64.5,-13.2);
\node[el,anchor=south] at (70,-8.7) {$\neg\phi$};
\draw[sbcmd] (rty.west) -- (46.5,-16) -- (46.5,-2.8);
\node[el,anchor=west,align=left] at (47.1,-8.6) {$j<b_a$:\\[-1pt]error class};
\draw[sbcmd] (rty) -- node[el,right=1pt,align=left]{$j=b_a$:\\[-1pt]rollback} (esc);
\draw[sbcmd] (39.5,-2.8) |- (esc.west);
\node[el,anchor=east,align=right] at (38.9,-23.5) {outside\\[-1pt]scope};
\draw[sbresp] (act.north east) .. controls (66,7.5) and (56,7.5) .. node[el,above=0.1pt]{transient} (act.north west);
\end{tikzpicture}

%% file: figures/fig_seq.tex
\begin{tikzpicture}[x=0.98mm,y=0.76mm,font=\scriptsize,
  head/.style={sbbox,minimum height=8mm,minimum width=22mm,font=\scriptsize},
  lhead/.style={head,fill=sbpale,line width=0.8pt},
  life/.style={draw=sbmid,line width=0.4pt,dash pattern=on 1.5pt off 1pt},
  dot/.style={circle,fill=sbnavy,inner sep=0pt,minimum size=1.3mm},
  note/.style={draw=sbmid,fill=sbgray,inner sep=1.2pt,font=\tiny,align=center,text=sbdark},
  state/.style={draw=sbnavy,fill=sbnavy,text=white,inner sep=1.3pt,font=\tiny\bfseries,rounded corners=1pt},
  ml/.style={font=\tiny,text=sbdark,fill=white,inner sep=0.5pt,above=0.2pt}]
\def\xo{10}\def\xp{38}\def\xa{64}\def\xb{88}\def\xh{114}\def\xc{144}\def\xd{170}
\node[head] at (\xo,0) {\textbf{Operator}};
\node[lhead] at (\xp,0) {\textbf{Planner /}\\[-1pt]\textbf{Synthesizer}};
\node[lhead] at (\xa,0) {\textbf{Worker} $W_{e_1}$\\[-1pt]{\tiny app-srv03}};
\node[lhead] at (\xb,0) {\textbf{Worker} $W_{e_2}$\\[-1pt]{\tiny web-ub02}};
\node[head,minimum width=26mm] at (\xh,0) {\textbf{Harness}\\[-1pt]{\tiny correlation table $\mathcal{T}$}};
\node[head,draw=sbdark] at (\xc,0) {\textbf{Agent} $e_1$ (no AI)\\[-1pt]{\tiny Server 2022, PS 7.4}};
\node[head,draw=sbdark] at (\xd,0) {\textbf{Agent} $e_2$ (no AI)\\[-1pt]{\tiny Ubuntu 22.04}};
\foreach \x in {\xo,\xp,\xa,\xb,\xh,\xc,\xd} \draw[life] (\x,-5.5) -- (\x,-117);
\draw[sbcmd] (\xo,-10) -- node[ml]{request: ``which can't update? fix the rest''} (\xp,-10);
\node[note,anchor=west] at (\xp+1,-15.5) {resolve $T$, $V^{*}$ (repository), $\phi$, scope, budget $B$, deadline $D$};
\draw[sbcmd] (\xp,-21) -- node[ml,pos=0.42]{spawn $(\tau, C_{e_1})$} (\xa,-21);
\draw[sbcmd] (\xp,-25) -- node[ml,pos=0.7]{spawn $(\tau, C_{e_2})$} (\xb,-25);
\draw[sbcmd] (\xa,-31) -- node[ml,pos=0.3]{probe (r01)} (\xc,-31);
\node[dot] at (\xh,-31) {};
\node[font=\tiny,text=sbnavy,anchor=north west,fill=white,inner sep=0.5pt] at (\xh+0.8,-31.6) {table entry (r01,\,$e_1$)};
\draw[sbcmd] (\xb,-36) -- node[ml,pos=0.45]{probe (r02)} (\xh,-36);
\node[note,anchor=west] at (\xh+1.5,-36.5) {$e_2$ offline: r02 queued until $D$};
\draw[sbresp] (\xc,-41) -- node[ml,pos=0.2]{winget absent; repository ok; 3.1\,GB free} (\xa,-41);
\node[dot,fill=sbsteel] at (\xh,-41) {};
\draw[sbnavy,line width=0.5pt] (\xa-5,-45) rectangle (\xc+5,-77);
\node[draw=sbnavy,fill=white,font=\tiny\bfseries,text=sbnavy,anchor=north west,inner sep=1pt] at (\xa-5,-45) {loop [until $\phi$ or $b_a$]};
\draw[sbcmd] (\xa,-51) -- node[ml,pos=0.62]{act: MSI install (r03)} (\xc,-51);
\draw[sbresp] (\xc,-55) -- node[ml,pos=0.5]{exit 1618} (\xh,-55);
\node[note,anchor=east] at (\xh-1.5,-57.5) {class \textsf{lock}: retry with backoff, no LLM call};
\draw[sbcmd] (\xh,-61) -- node[ml]{re-dispatch (r04)} (\xc,-61);
\draw[sbresp] (\xc,-65) -- node[ml,pos=0.62]{exit 0 (recorded, not trusted)} (\xa,-65);
\draw[sbcmd] (\xa,-69) -- node[ml,pos=0.62]{verify (r05)} (\xc,-69);
\draw[sbresp] (\xc,-73.5) -- node[ml,pos=0.62]{\{version: $V^{*}$, service: running\}: $\phi$ holds} (\xa,-73.5);
\node[state] at (\xa,-81) {DONE};
\node[font=\tiny,text=sbdark,anchor=west,fill=white,inner sep=0.6pt] at (\xa+4,-81) {recipe admitted (Server 2022, pwsh 7)};
\draw[sbfeed] (\xd,-86) -- node[ml,pos=0.5]{check-in (+6 min)} (\xh,-86);
\draw[sbcmd] (\xh,-90) -- node[ml]{deliver queued r02} (\xd,-90);
\draw[sbresp] (\xd,-94) -- node[ml,pos=0.3]{candidate $V^{*}$ (r02)} (\xb,-94);
\node[dot,fill=sbsteel] at (\xh,-94) {};
\draw[sbnavy,line width=0.5pt] (\xb-5,-97) rectangle (\xd+5,-104);
\node[font=\tiny,text=sbdark,fill=white,inner sep=0.6pt] at ({(\xb+\xd)/2},-100.5) {loop: trusted recipe hit; dry run, act, verify (r06--r08); $\phi$ holds after one act};
\node[state] at (\xb,-108.5) {DONE};
\draw[sbresp] (\xa,-108.5) -- node[ml,pos=0.5]{terminal record + rids} (\xp,-108.5);
\draw[sbresp] (\xb+0,-112.5) -- node[ml,pos=0.72]{terminal record + rids} (\xp,-112.5);
\draw[sbcmd] (\xp,-116.5) -- node[ml]{answer (claim map checked)} (\xo,-116.5);
\end{tikzpicture}

%% file: figures/fig_walk.tex
\begin{tikzpicture}[x=1mm,y=1mm,font=\scriptsize,
  chip/.style={draw=sbmid,fill=white,minimum width=41mm,text width=39.5mm,align=flush left,minimum height=4.4mm,inner sep=0.8pt,font=\tiny,text=sbdark,rounded corners=0.8pt},
  prb/.style={chip},
  pln/.style={chip,fill=sbgray},
  act/.style={chip,draw=sbnavy,fill=sbpale,line width=0.7pt},
  ver/.style={chip,draw=sbnavy,line width=0.7pt,double=white,double distance=0.5pt},
  hrn/.style={chip,draw=sbmid,dash pattern=on 1pt off 0.8pt},
  ok/.style={chip,draw=sbnavy,fill=sbnavy,text=white,font=\tiny\bfseries},
  no/.style={chip,draw=sbmid,fill=sbmid,text=white,font=\tiny\bfseries},
  lh/.style={draw=sbdark,fill=white,minimum width=41mm,text width=39.5mm,align=center,minimum height=7mm,inner sep=1pt,font=\scriptsize}]
\def\dy{5.6}
\node[lh] at (21,0) {\textbf{fin-ws07}\\[-1pt]{\tiny Windows 10 22H2, PowerShell 5.1}};
\node[lh] at (67,0) {\textbf{app-srv03}\\[-1pt]{\tiny Windows Server 2022, PowerShell 7.4}};
\node[lh] at (113,0) {\textbf{web-ub02}\\[-1pt]{\tiny Ubuntu 22.04, bash 5.1, apt}};
\node[lh] at (159,0) {\textbf{db-rk01}\\[-1pt]{\tiny Rocky Linux 9, bash 5.1, dnf}};
\foreach [count=\i, remember=\i as \j (initially 0)] \st/\tx in {
  hrn/{collect $\Sigma$: fresh; no reboot pending},
  prb/{probe: installer policy \texttt{DisableMSI} $=2$},
  pln/{fix would change machine policy: outside scope},
  no/{INFEASIBLE \textperiodcentered{} policy\_block \textperiodcentered{} evidence r11}} {
  \node[\st] (a\i) at (21,{-2.5-\i*\dy}) {\tx};
  \ifnum\j>0 \draw[sbcmd] (a\j) -- (a\i); \fi
}
\node[font=\tiny\itshape,text=sbdark,align=center] at (21,{-2.5-5.6*\dy}) {0 actions: nothing that could\\[-1pt]fail on this machine was run};
\foreach [count=\i, remember=\i as \j (initially 0)] \st/\tx in {
  hrn/{capability fact: \texttt{winget} absent on this host},
  prb/{probe: repository reachable; 3.1\,GB free; no recipe},
  pln/{plan: upgrade from the agent's MSI package},
  act/{act: \texttt{msiexec} $\rightarrow$ exit 1618 (installer busy)},
  hrn/{harness: class \textsf{lock}, backoff, re-dispatch},
  act/{act: exit 0 (recorded, not trusted)},
  ver/{verify: \{version: $V^{*}$, service: running\} $\Rightarrow\phi$},
  ok/{DONE \textperiodcentered{} recipe admitted}} {
  \node[\st] (b\i) at (67,{-2.5-\i*\dy}) {\tx};
  \ifnum\j>0 \draw[sbcmd] (b\j) -- (b\i); \fi
}
\foreach [count=\i, remember=\i as \j (initially 0)] \st/\tx in {
  hrn/{DEFERRED: offline at start; envelope queued},
  hrn/{check-in after 6 min; live state refreshed},
  pln/{trusted recipe hit (Ubuntu 22.04, bash, apt)},
  prb/{probe: \texttt{apt-cache policy mon-agent} $\rightarrow V^{*}$},
  pln/{dry run: \texttt{apt-get -s} \dots{} clean},
  act/{act: \texttt{apt-get install --only-upgrade}},
  ver/{verify: \texttt{dpkg-query}, \texttt{systemctl} $\Rightarrow\phi$},
  ok/{DONE \textperiodcentered{} one act}} {
  \node[\st] (c\i) at (113,{-2.5-\i*\dy}) {\tx};
  \ifnum\j>0 \draw[sbcmd] (c\j) -- (c\i); \fi
}
\foreach [count=\i, remember=\i as \j (initially 0)] \st/\tx in {
  prb/{probe: \texttt{dnf check-update mon-agent} $\rightarrow V^{*}$},
  pln/{dry run: \texttt{dnf --assumeno upgrade} $\rightarrow$ size},
  hrn/{live state: \texttt{/} has 12\,MB free, too little},
  pln/{freeing space would delete data: outside scope},
  no/{INFEASIBLE \textperiodcentered{} insufficient\_resource \textperiodcentered{} r31, r32}} {
  \node[\st] (d\i) at (159,{-2.5-\i*\dy}) {\tx};
  \ifnum\j>0 \draw[sbcmd] (d\j) -- (d\i); \fi
}
\node[font=\tiny\itshape,text=sbdark,align=center] at (159,{-2.5-6.6*\dy}) {0 actions: the dry run, not a failed\\[-1pt]install, showed the blocker};
\foreach \x in {44,90,136} \draw[sbmid,line width=0.3pt,dash pattern=on 1pt off 1pt] (\x,3.5) -- (\x,-49.5);
\begin{scope}[yshift=-53mm]
\node[prb,minimum width=13mm,text width=12mm,align=center] at (12,0) {probe};
\node[pln,minimum width=19mm,text width=18mm,align=center] at (32,0) {plan / dry run};
\node[act,minimum width=13mm,text width=12mm,align=center] at (52,0) {act};
\node[ver,minimum width=13mm,text width=12mm,align=center] at (68,0) {verify};
\node[hrn,minimum width=22mm,text width=21mm,align=center] at (88,0) {harness / collector};
\node[ok,minimum width=13mm,text width=12mm,align=center] at (108,0) {DONE};
\node[no,minimum width=17mm,text width=16mm,align=center] at (126,0) {INFEASIBLE};
\node[font=\tiny,text=sbdark,anchor=west] at (137,0) {$V^{*}$: repository release version};
\end{scope}
\end{tikzpicture}